\documentclass[twocolumn,tighten]{aastex701}
\usepackage{xcolor}
\usepackage{placeins}

\shorttitle{Fast jet features and the GeV flares of 3C\,84}
\shortauthors{J.-Y. Kim}

\begin{document}

\title{Superluminal features in the jet of 3C\,84 and the GeV and TeV flares of 2022--2026}

\author{Jae-Young Kim}
\affiliation{Department of Physics, College of Natural Sciences, Ulsan National Institute of Science and Technology (UNIST), 50 UNIST-gil, Eonyang-eup, Ulju-gun, 44919 Ulsan, Republic of Korea}
\email{jaeyoungkim@unist.ac.kr}

\begin{abstract}
Where and how $\gamma$-rays are produced in relativistic jets remains debated. In nearby radio galaxies, the emission can be connected to jet features resolved near the central engine. The radio galaxy 3C\,84 had three GeV flares in 2022--2026, with TeV outbursts in the first and the last, the latter at record levels. We followed flux-density maxima along the jet ridge in 64 Very Long Baseline Array images at 43\,GHz in 2020.0--2026.6, and in two dimensions with the wavelet-based method WISE. Two features, F1 and F2, moved at 2.1 and 1.8\,mas\,yr$^{-1}$ (2.6$c$ and 2.2$c$) at 0.8--1.4\,pc (projected) from the core, faster than any other identified feature, and decelerated within a year. The counterjet moved outward at 0.09\,mas\,yr$^{-1}$. The speed of F1 limits the viewing angle to at most 42$^\circ$ and requires a Lorentz factor of at least 2.8. If the counterjet motion is a bulk flow along the same axis, the viewing angle is at least 13$^\circ$ and the Doppler factor is at most 4.6. At constant speed, F1 and F2 left the core in 2023.3, near the end of the 2022--2023 flare, and in 2023.7--2023.9, during the largest 43\,GHz flare of the core. After F2 reached F1, the fractional polarization increased from 0.9--2.3\% to 2.1--4.2\%, higher than the 0.4\% of the core. We suggest that F1 and F2 are disturbances ejected from the core that became bright where they interacted with slower jet material. Further monitoring can show whether the 2026 flare launched another disturbance.
\end{abstract}

\keywords{Active galactic nuclei (16) --- Radio galaxies (1343) --- Relativistic jets (1390) --- Gamma-ray sources (633) --- Very long baseline interferometry (1769)}

\section{Introduction}

The production site and the physical processes of the $\gamma$-ray emission of relativistic jets are still under debate. Nearby radio galaxies are suitable targets for this question, because their jets can be resolved close to the central black hole. 3C\,84 (NGC\,1275, $z=0.0176$, \citealt{Strauss1992}) is one of the few radio galaxies detected at GeV and TeV energies \citep{Abdo2009,Aleksic2012,MAGIC2018,Rieger2018}. Studies of the counterjet suggest a viewing angle of 30$^\circ$--65$^\circ$ \citep{Walker1994,Fujita2017}, while the motions of its outer lobes and models of its spectral energy distribution suggest 11$^\circ$--25$^\circ$ \citep{Lister2009,Abdo2009,Tavecchio2014}. The current parsec (pc)-scale jet was restarted around 2005 \citep{Nagai2010}. Its head, C3, moved at $\approx0.2$\,mas\,yr$^{-1}$ \citep{Weaver2022,Kam2024} and stopped at $r\approx3$\,mas in 2016.7--2018.0, probably at a dense clump \citep{Kino2021}. Two nuclear peaks in the east--west direction were seen at 86\,GHz in 2008--2015 \citep{Oh2022} and in later very-long-baseline interferometry (VLBI) images \citep{Kim2019,Punsly2021}.

Since late 2022, 3C\,84 has shown three GeV flares. The first, the brightest in a decade, occurred in 2022--2023 with TeV outbursts \citep{Blanch2022,Cao2025,Godambe2024}. A short flare followed in early 2025. The third began in mid-2026, when the GeV, TeV and optical fluxes reached record levels \citep{vanZyl2026,Xiang2026,Paneque2026,Khurana2026} and IceCube provided only upper limits on the neutrino flux \citep{IceCube2026a,IceCube2026b}. VLBI observations starting from an earlier period revealed a knot that was deflected and accelerated to $1.6c$ \citep{Park2024}, subcomponents that left C3 \citep{Kam2024}, and changes of the jet rails and launching direction \citep{Foschi2025}. Overlapping filaments \citep{Debbrecht2026} and magnetic reconnection \citep{Wang2026} have been suggested for the 2022--2023 flare, and an increase of the fractional polarization at $\approx1.5$\,pc for the 2025 flare \citep{Paraschos2026}. Earlier GeV flares were associated with components ejected from the core \citep{Paraschos2022,Paraschos2023} and with interactions between fast and slow parts of the jet \citep{Hodgson2021}. However, no jet feature has been followed through the recent flares, and it is still unclear whether the three events are physically connected.

It is difficult to follow individual features in 3C\,84 with VLBI. The jet is broad, bends to the west at 2--4\,mas, and contains slow and stationary emission through which faster features pass. The results of Gaussian model fitting \citep{Jorstad2017,Lister2018,Weaver2022} then depend on how the components are chosen and cross-identified between epochs. Multi-scale decomposition with WISE \citep{Mertens2015,Mertens2016} avoids such choices and has been applied to 3C\,84 \citep{Hodgson2021,Park2024}. \citet{Kovalev2026} followed a simpler quantity, the brightness along the jet ridge, and found a fast disturbance that passed through slower features in TXS\,0506+056. We applied the same approach to 3C\,84 at 43\,GHz in 2020.0--2026.6, followed features in two dimensions with WISE, and compared the jet motions with the $\gamma$-ray light curve. We adopt the Planck 2018 cosmology ($H_0=67.7$\,km\,s$^{-1}$\,Mpc$^{-1}$, $\Omega_{\rm m}=0.31$, \citealt{Planck2020}), for which 1\,mas $=0.370$\,pc in projection and 1\,mas\,yr$^{-1}$ $=1.228c$.

\section{Data and methods}\label{sec:data}

\begin{figure*}
\centering
\includegraphics[width=\textwidth]{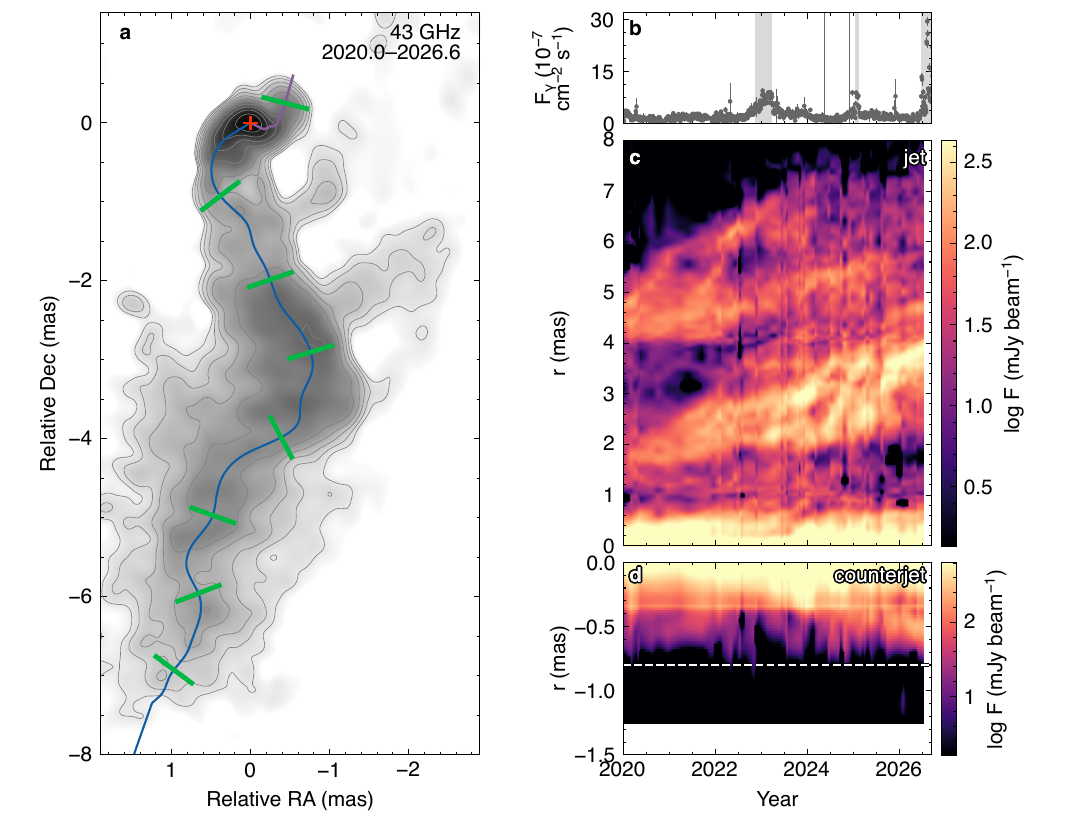}
\caption{The 43\,GHz VLBA data of 2020.0--2026.6. (a) Stacked Stokes $I$ image of the 64 epochs (0.2\,mas beam, logarithmic gray scale with darker shades for higher intensity, contours start at 0.1\% of the peak and increase by factors of 2), with the jet ridge (blue), the counterjet ridge (purple), the core (red cross) and example boxes (green) of $0.04\times0.6$\,mas, as used in panels (c) and (d). (b) \textit{Fermi}-LAT photon flux (0.1--100\,GeV, 3-day bins), with the GeV flares shaded. (c) Mean intensity in the boxes along the jet ridge, $F(t,r)$, where $r$ is the radial distance from the core. (d) The counterjet side ($r<0$) in the same boxes, with its own color scale. The white dashed line marks the $3\sigma$ end of the counterjet ridge. Panels (c) and (d) are interpolated in time for display (Figure~\ref{fig:dataraw} shows the same without interpolation).}\label{fig:data}
\end{figure*}

\begin{figure*}
\centering
\includegraphics[width=\textwidth]{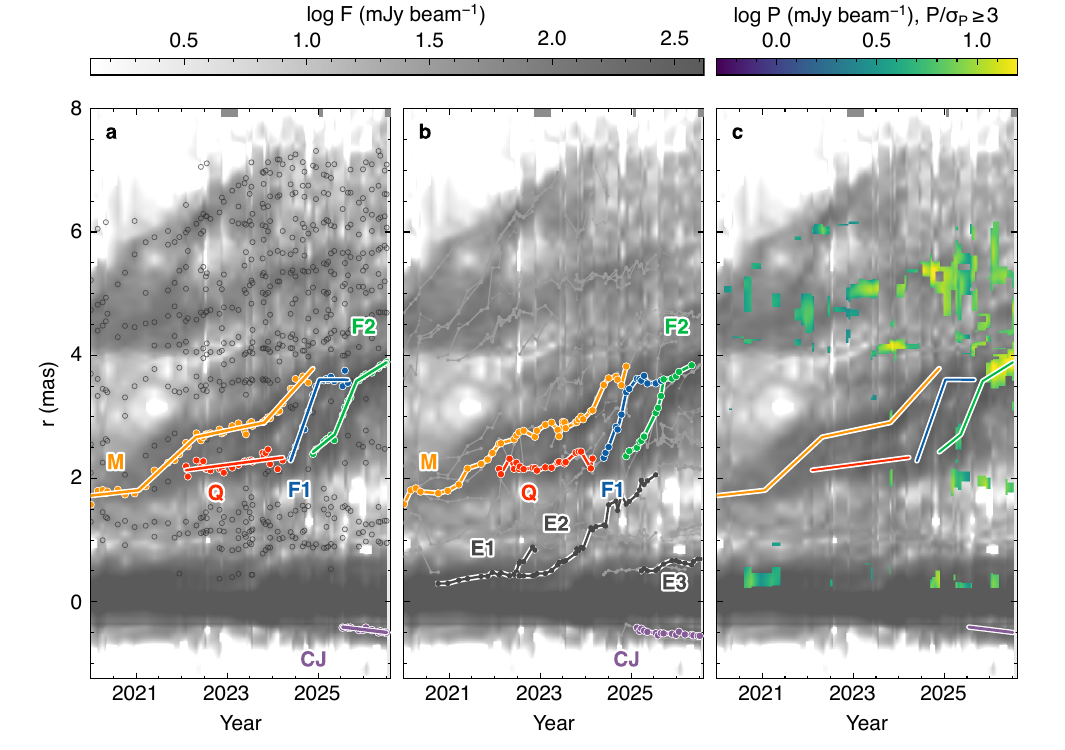}
\caption{Features at 43\,GHz in 2020.0--2026.6. (a) $F(t,r)$ as in Figure~\ref{fig:data}c, with all local maxima of the profiles (small open circles), the maxima assigned to F1, F2, M, Q and the counterjet (CJ, filled) and the piecewise-linear fits of $r(t)$ (lines). (b) The same $F(t,r)$ with the WISE results. Thin gray lines are the WISE tracks found in at least seven of ten runs. Dark lines are the near-core features E1, E2 and E3. Colored points are WISE detections cross-identified with the assigned maxima, for F2 also its detections off the ridge, and for the counterjet its WISE track from 2025.0. (c) Debiased linearly polarized intensity, $P$, where $P\geq3\sigma_P$ ($\sigma_P$ is the image noise of $P$), over $F(t,r)$ in gray, with the fits of panel (a). Gray bars at the top mark the GeV flares. The panels are interpolated in time for display (Figure~\ref{fig:kinraw} shows the same without interpolation).}\label{fig:kin}
\end{figure*}

We used 64 epochs of VLBA 43\,GHz observations of 3C\,84 from the VLBA-BU-BLAZAR and BEAM-ME programs \citep{Jorstad2017,Weaver2022} obtained in 2020.0--2026.6 (Figure~\ref{fig:data}). In Difmap \citep{Shepherd1997}, we restored the CLEAN components of each epoch with circular beams of 0.2 and 0.4\,mas and added the residual map. The median image noise, $\sigma_{\rm img}$, is 1.15\,mJy\,beam$^{-1}$. 
We aligned all images on the core and averaged them into stacked images. 
For this, we took the western of the nuclear peaks in the images restored with a 0.15\,mas beam as the core \citep{Punsly2021,Park2024}, because this choice keeps the jet at $\gtrsim$1\,mas in place between epochs (Appendix~\ref{app:raw}). 
Appendices~\ref{app:raw}, \ref{app:15} and \ref{app:gev} present the details of the methods, an additional validation with the 15\,GHz MOJAVE data \citep{Lister2018}, and the definitions of the GeV flares.
Similar to \citet{Kovalev2026}, we measured the emission along a ridge line, which follows the brightest emission of the stacked image on circles around the core (Figure~\ref{fig:data}a). In each image restored with the 0.2\,mas beam, we measured the mean intensity, $F$, in boxes of $0.04\times0.6$\,mas perpendicular to the ridge, every 0.02\,mas in radial distance from the core, $r$. 
The profiles in time order form a time--distance diagram, $F(t,r)$ (Figures~\ref{fig:data}c,d and \ref{fig:dataraw}), in which a moving feature appears as an inclined bright band with high intensity. In $F(t,r)$ we took local maxima with $F\geq5\sigma$ as candidate positions of features and identified features as such bands by visual inspection. We assigned to each feature the maxima along its band and accepted only features followed over at least five epochs. We fitted $r(t)$ with continuous piecewise-linear models and accepted a change of speed if the fit improved significantly (e.g., lowered the Bayesian information criterion by more than 6). Unless noted otherwise, uncertainties cited hereafter are 16--84\% intervals from bootstrap resampling of the positions. The uncertainties of the WISE proper motions, of the counterjet speeds in Appendix~\ref{app:cj} and of the speeds of the clusters of CLEAN components are $1\sigma$ errors of least-squares fits. For the counterjet positions, we fitted one straight line to the maxima after 2025.5, and we tested the significance of its motion with other methods (Appendix~\ref{app:cj}, Table~\ref{tab:cj}). We integrated the flux densities of the moving features and the core over $0.6\times0.6$\,mas boxes centered on their maxima.

WISE \citep{Mertens2015} was also applied to the same individual images. WISE decomposes each image into wavelet scales, detects significant features at each scale, and cross-identifies them between epochs. We call a feature followed in this way a WISE track, and we kept tracks of at least five epochs that WISE found in at least seven of ten runs with different settings. WISE was applied to the images blindly without prior knowledge of $F(t,r)$ and without limits on the time range (Appendix~\ref{app:wise}). Only after the WISE runs, we cross-identified its detections inside the boxes with the maxima in $F(t,r)$, within 0.06\,mas in $r$ at the same epoch. Straight-line fits to the WISE positions then provided two-dimensional component motions. We also performed an additional test with the CLEAN components. We grouped the brightest components of each epoch into clusters by their positions alone, and we identified the clusters with the features afterwards (Appendix~\ref{app:cc}, Table~\ref{tab:cc}).

We also imaged Stokes $Q$ and $U$ in Difmap with natural weighting to investigate the linear polarization of the moving features and its relation with the kinematic and multi-wavelength events.  From $Q$, $U$ and $I$ flux densities integrated in the same boxes, we obtained the Rice-debiased polarized flux density, $P$, and $P/I$. In the $0.6\times0.6$\,mas boxes, the median noise is $P_{\rm rms}=6.8$\,mJy, and we regarded $P$ as detected if $P\geq3P_{\rm rms}$.

We compared the kinematics with the 3-day, 0.1--100\,GeV \textit{Fermi}-LAT light curve from the Light Curve Repository \citep{Abdollahi2023}, with all bins of test statistic of at least 4 (Figure~\ref{fig:data}b). We defined a GeV flare as an interval in which the 30-day running median exceeded twice the median of 2020.0--2026.8 for at least 0.03\,yr (Appendix~\ref{app:gev}). This leads to three flares, in 2022.87--2023.24, 2025.03--2025.11 and 2026.47--2026.73 (shaded in Figure~\ref{fig:data}b). TeV outbursts were also reported in 2022.91--2023.08 \citep{Blanch2022,Cao2025,Godambe2024}, on 2026 August 9--10 \citep{Xiang2026} and in mid-September 2026 \citep{Paneque2026,Khurana2026}, after our last VLBI epoch of 2026 July 5.

\section{Results}\label{sec:res}

\begin{figure*}
\centering
\includegraphics[width=\textwidth]{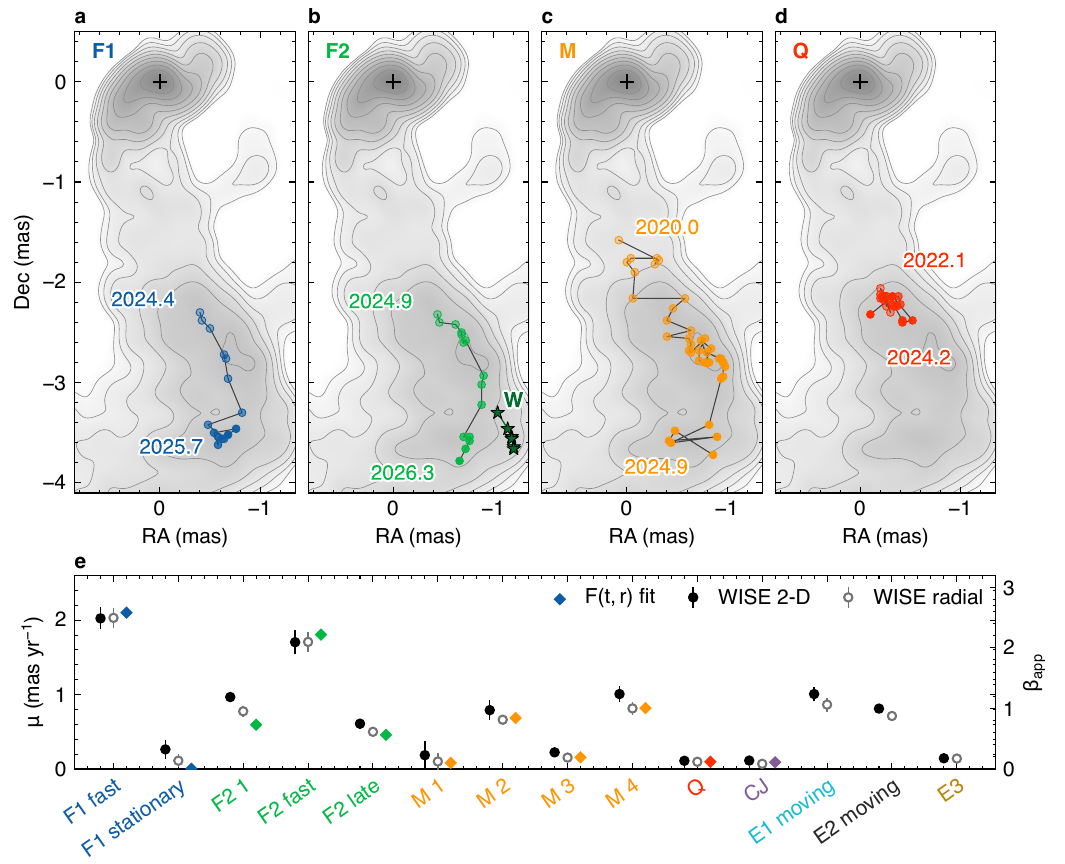}
\caption{Two-dimensional motions from WISE at 43\,GHz. (a--d) WISE positions of F1, F2, M and Q on the stacked image of 2020.0--2026.6 (0.2\,mas beam, logarithmic gray scale), with symbol opacity increasing with time and the first and last epochs written next to them. Dark-green stars in (b) mark the off-ridge WISE track W. The cross marks the core. (e) Proper motions of the segments from the WISE two-dimensional fits (filled circles), from the radial distance of the same positions (open circles) and from $F(t,r)$ (diamonds), as absolute values. The two-dimensional speed of the counterjet is raised by a drift of $\approx0.15$\,mas to the north.}\label{fig:wise2d}
\end{figure*}

Figure~\ref{fig:data} shows the stacked image and $F(t,r)$. Various outward motions along the whole jet can be seen, including many slow and fast features as inclined bands over one to several years. Some bright features at $r\approx2$--4\,mas moved much faster than the rest. We label these fast features as F1 and F2, the slow feature that moved and accelerated as M, and the quasi-stationary feature as Q (Figures~\ref{fig:kin}a and \ref{fig:kinraw}, Table~\ref{tab:kin}). In the stacked image of 2010--2026 (Figure~\ref{fig:global}a), those features are located west of the southward path of C3 \citep{Nagai2010,Kino2021}.

WISE recovered the same bright features without our identifications (Figure~\ref{fig:kin}b). Its tracks follow M, Q and the counterjet, and near the core it tracked three slower features without counterparts in $F(t,r)$, which we name E1, E2 and E3 and describe in Appendix~\ref{app:wise}. The two methods largely overlap. WISE has a detection within 0.06\,mas of 83 of the 105 maxima assigned to F1, F2, M and Q (15 of 16 for F1, 38 of 45 for M, 21 of 25 for Q, and 9 of 19 for F2, which was located off the ridge in 2025.1--2025.8), and of 9 of the 11 maxima of the counterjet. For F1 and F2 the WISE tracks are short, so that we used the WISE detections cross-identified with their $F(t,r)$ maxima and, for F2, also its five detections off the ridge (Appendix~\ref{app:wise}). Their WISE speeds are therefore a consistency check, and we base the kinematics on $F(t,r)$, in which the moving features are easier to identify. The clusters of the CLEAN components showed the same sequence of events. Over the fast segments of F1 and F2 and the two following epochs, they moved at $1.65\pm0.12$ and $1.72\pm0.22$\,mas\,yr$^{-1}$, in agreement with the $1.78\pm0.12$ and $1.61\pm0.13$\,mas\,yr$^{-1}$ from $F(t,r)$ in the same epochs (Table~\ref{tab:cc}).

The detailed motions of the major moving features are complicated. F1 appeared at $r\approx2.3$\,mas in 2024 May, at the position of Q, and moved to $r\approx3.6$\,mas at $2.10^{+0.06}_{-0.05}$\,mas\,yr$^{-1}$ ($\beta_{\rm app}=2.58$). There it reached M and stopped at $2025.02^{+0.04}_{-0.02}$. Similarly, F2 appeared at $r\approx2.4$\,mas in 2024 November and moved at $0.59\pm0.13$\,mas\,yr$^{-1}$ ($\beta_{\rm app}=0.73$) until $2025.37^{+0.00}_{-0.02}$. It then moved at $1.80^{+0.10}_{-0.11}$\,mas\,yr$^{-1}$ ($\beta_{\rm app}=2.22$, four maxima) until it reached F1 at $2025.83^{+0.08}_{-0.02}$. The merged feature moved at 0.46\,mas\,yr$^{-1}$ ($\beta_{\rm app}=0.56$) to $r=3.89$\,mas by 2026.51. In two dimensions, WISE gives $2.02\pm0.15$\,mas\,yr$^{-1}$ ($\beta_{\rm app}=2.49\pm0.18$) for F1 and $1.70\pm0.16$\,mas\,yr$^{-1}$ ($\beta_{\rm app}=2.09\pm0.20$) for F2, toward position angles of 193$^\circ$ and 192$^\circ$ (Figure~\ref{fig:wise2d}). No other identified feature moved faster than 1.5\,mas\,yr$^{-1}$ in either method (Table~\ref{tab:kin}). Figure~\ref{fig:img} shows these features in the images of all 25 epochs of 2024.40--2026.51.

WISE also tracked a bright pattern, W, at the end of the path of F2 in 2026.05--2026.51. It was located 0.55--0.61\,mas west of the F1+F2 merged feature, outside the ridge boxes, and therefore not cross-identified with $F(t,r)$ (Figure~\ref{fig:wise2d}b). It moved at 0.5--0.8\,mas\,yr$^{-1}$ ($\beta_{\rm app}=0.6$--1.0), slower than F1 and F2. The clusters of CLEAN components also recover W (Appendix~\ref{app:cc}). W can be F2 on its own path or a shock that propagated there (Appendix~\ref{app:wise}), and in this work we regard F2 as merged with F1 and W as a separate pattern.

M moved from $r\approx1.7$ to 3.8\,mas at 0.08--0.82\,mas\,yr$^{-1}$ ($\beta_{\rm app}=0.10$--1.01), with faster segments in 2021.06--2022.32 and 2023.82--2024.89. Before F1 appeared, the flux density of M increased from 1.0\,Jy at 2022.89 to 3.2\,Jy at 2023.95. Q separated from M in early 2022 and stayed at $r\approx2.1$--2.3\,mas (0.10\,mas\,yr$^{-1}$, $\beta_{\rm app}=0.12$) until F1 appeared there. The WISE speeds of M and Q agree with these (Table~\ref{tab:kin}). The counterjet maximum moved from $r=-0.42$ to $-0.50$\,mas in 2025.54--2026.51 at $0.090\pm0.008$\,mas\,yr$^{-1}$ ($\beta_{\rm app}=0.111$). The displacement is small but was followed over 11 epochs, and the speed differs from zero by $6\sigma$ with the more conservative least-squares uncertainty of 0.015\,mas\,yr$^{-1}$. 
The WISE track of the counterjet gives $0.070\pm0.012$\,mas\,yr$^{-1}$ ($\beta_{\rm app}=0.086$) from 17 epochs since 2025.0.
The centroid of the CLEAN components on the counterjet side and a Gaussian component fitted in the image plane show basically the same motion, at 0.07--0.10\,mas\,yr$^{-1}$ (Figures~\ref{fig:img}c and \ref{fig:cjdist}, Table~\ref{tab:cj}). The centroid also did not move by more than 0.05\,mas when the core was brightest (Appendix~\ref{app:cj}). 

\begin{figure*}
\centering
\includegraphics[width=\textwidth]{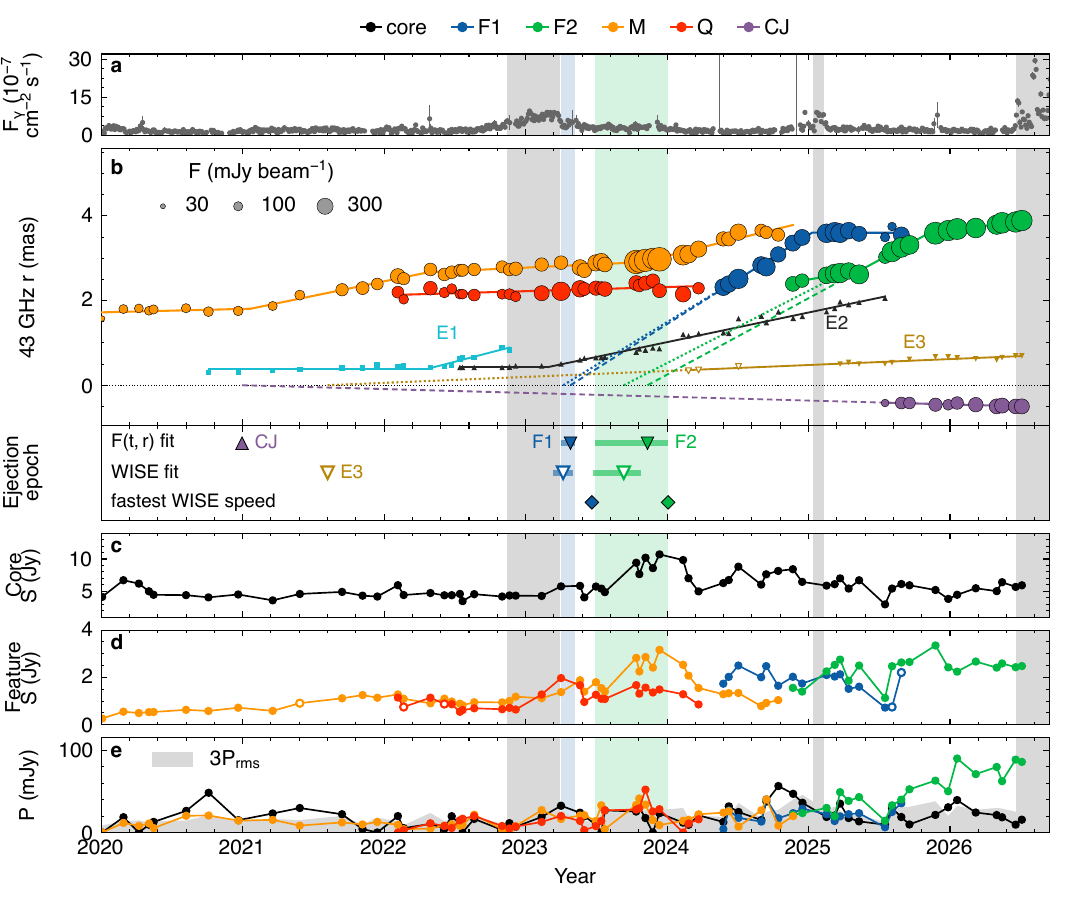}
\caption{Timing of the jet features and the GeV flares. (a) \textit{Fermi}-LAT flux (3-day bins), with the GeV flares shaded in gray in all panels. (b) Radial distance of the features from the maxima in $F(t,r)$ (symbol area proportional to $F$) and of E1, E2 and E3 from WISE (open symbols outside any track), with the fits. The dashed and dotted lines extrapolate the $F(t,r)$ and WISE fits to $r=0$. The lower part shows the resulting ejection epochs in three rows, from the $F(t,r)$ fit (F1, F2 and the counterjet), from the WISE fit (F1, F2 and E3) and from the fastest WISE speed (F1 and F2, Section~\ref{sec:timing}). The horizontal bars are the 16--84\% ranges, and the blue and green bands in all panels repeat those of the $F(t,r)$ fit. (c) Flux density of the core and (d) of the features in $0.6\times0.6$\,mas boxes (open below the noise criterion). (e) Debiased polarized flux density in the same boxes.}\label{fig:timing}
\end{figure*}

F1 and F2 also differed from the other features in polarization. F1 was weakly polarized and exceeded $3P_{\rm rms}$ in only 5 of its 16 epochs, while F2 reached 14--52\,mJy before the merger and exceeded $3P_{\rm rms}$ in 8 of these 11 epochs. After the merger, the polarized flux density increased to 90\,mJy (fractional polarization 4.2\%) at 2026.05 and was still 86--89\,mJy (3.7--3.9\%) at 2026.46--2026.51 (Figures~\ref{fig:kin}c and \ref{fig:timing}). 
Before the merger, the sum of the polarized flux densities of F1 and F2 was 21--75\,mJy, so that most of this increase can be due to their addition. However, the fractional polarization of F2 increased from 0.9--2.3\% to 2.1--4.2\%, while that of F1 was at most 1.9\% (Figure~\ref{fig:polfrac}), and the polarized emission is concentrated at the merged feature (Figure~\ref{fig:img}b).
Thus, neither the addition nor a higher total flux density alone explains the increase.

Lastly, the median flux densities of F1, F2, M and Q were 1.1--2.5\,Jy (Figure~\ref{fig:timing}d). The flux density of the 43\,GHz core was 4.3\,Jy during the 2022--2023 flare and increased to 5.7--5.8\,Jy in 2023.25--2023.38. It reached its largest values, 9.4--10.7\,Jy, in 2023.78--2024.11 (Figure~\ref{fig:timing}c).

\section{Discussion}

\subsection{Jet kinematics and viewing angle}\label{sec:kin}

To our knowledge, F1 and F2 are the fastest well-measured features in 3C\,84. Their apparent speeds of 2.2--2.6$c$ are much higher than the 1.2--1.6$c$ reported before \citep{Kam2024,Park2024}. Both features became significantly slower after their fast motion, so that a single steady flow cannot explain their emission (Section~\ref{sec:timing}). The fastest apparent motions set the upper envelope of the speed within 4\,mas of the core (Figure~\ref{fig:wise}c). Therefore we suggest that their motions reflect, at least in part, the physical motion of the flow. If F1 and F2 are instead patterns such as shocks, the flow that passes through them is faster, and the Lorentz factor below remains a lower limit.

Bearing this in mind,
we relate the apparent speed and the Doppler factor of a feature to its intrinsic speed, $\beta$, and its angle to the line of sight, $\theta$, with \citep{UrryPadovani1995}
\begin{equation}
\beta_{\rm app}=\frac{\beta\sin\theta}{1\mp\beta\cos\theta}, \qquad \delta=\frac{1}{\Gamma\,(1-\beta\cos\theta)},
\label{eq:betaapp}
\end{equation}
where the upper (lower) sign is for the approaching jet (receding counterjet) and $\Gamma=(1-\beta^2)^{-1/2}$. On the approaching side, Equation~(\ref{eq:betaapp}) requires $\Gamma\geq(1+\beta_{\rm app}^2)^{1/2}$ and $\theta\leq2\arctan(1/\beta_{\rm app})$ \citep{VermeulenCohen1994,Cohen2007}, as derived in Appendix~\ref{app:geom}. 
For F1, $\beta_{\rm app}=2.58^{+0.07}_{-0.06}$ requires $\theta\lesssim42^\circ$ and $\Gamma\gtrsim2.8$.  On the receding side, $\beta_{\rm app}<\tan(\theta/2)$ for any $\beta<1$ so $\theta\geq2\arctan\beta_{\rm app}$ holds. The measured counterjet $\beta_{\rm app}=0.111^{+0.011}_{-0.010}$ gives $\theta\gtrsim12.6^\circ$, or a slightly looser $\theta\gtrsim9.8^\circ$ for the WISE speed ($\beta_{\rm app}=0.086$). Both limits come only from measured speeds on each side and do not need identified pairs of the jet and the counterjet. Nevertheless, the lower limit holds only if the counterjet motion is a bulk flow and not a pattern, for example due to changing foreground free--free absorption \citep{Walker1994}. Also, the joint limit from both the approaching and the receding jet requires them to share a common axis, while the motions of F1 and F2 already show a bend. The viewing angle of a bent flow or of a reconnection-driven jet launched in an arbitrary direction is not constrained in this way. Thus, for an axisymmetric jet in 3C\,84, we suggest a range of $\theta=13^\circ$--$42^\circ$ (Figure~\ref{fig:geom}a). In this range, plasma that moves along this axis cannot have $\delta$ above $1/\sin\theta$, which is 4.6 at $12.6^\circ$ and 5.9 at $9.8^\circ$. F1 and F2 have $\delta=0.3$--4.1 and 1.0--3.9 (Figure~\ref{fig:geom}b). They reach the $\delta=3.5$ of the model for the 2022--2023 TeV outbursts by \citet{Godambe2024} for $\theta\lesssim16^\circ$, and the $\delta=2.45$ of an intermediate state in the same study for $\theta\lesssim24^\circ$. The $\delta=20$ used for the LHAASO TeV outburst \citep{Cao2025} needs $\theta\leq2.9^\circ$, which is difficult to explain with our assumed axisymmetric flow but can be allowed if the jet is bent.

\subsection{Origin of the GeV flares}\label{sec:timing}

Magnetic reconnection downstream in the jet was proposed for the 2022--2023 flare \citep{Wang2026}. F1 and F2 can be reconnection-driven minijets \citep{Giannios2009}, and more than one $\gamma$-ray emission region was suggested for 3C\,84 \citep{Hodgson2018}. However, F1 and F2 are the fastest features followed in 3C\,84 to date, and they kept these speeds over 0.5--0.6\,yr and 0.9--1.3\,mas. This points to a relation with bulk motion. Also, reconnection in F1 and F2 alone does not explain the flares of the 43\,GHz core (Figure~\ref{fig:timing}c). We therefore examine an alternative, in which F1 and F2 left the core as faint components and became bright where they met slower features. F1 appeared at the position of Q and stopped at M, and F2 stopped where it reached F1.

Below we discuss why F1 and F2 were faint in the inner jet. F1 was not detected inside 2.3\,mas. It appeared at the position of Q, where the jet starts to bend to the west, with 1.7\,Jy, 3.4--8.5 times the 0.2--0.5\,Jy of the inner jet at its extrapolated positions. F1 then decelerated within 0.6\,yr and stopped where M had been. A blob that expands adiabatically fades along its path. F1 instead became bright suddenly at Q, which compression, particle acceleration, a change of $\delta$, or opacity can explain. We suggest that a fast component moved through the inner jet with a low intrinsic emissivity, as proposed for the spine of TXS\,0506+056 \citep{Kovalev2026}. It became bright when it met the slower material of Q and M. The slower motion of F2 before its fast segment can then originate from blending with slower emission at $r\approx2.4$--2.7\,mas, and its fast motion can represent the same kind of underlying fast bulk motion.

In this picture, we assume that F1 and F2 kept the same speeds from the core outward. We use only the fastest segments of their trajectories, which may reflect the bulk motion. The constant speed is an assumption, because the inner jet is curved, and E1 and E2 stayed at $r\approx0.4$\,mas for $\approx1.6$ and 0.6\,yr before they moved (Figure~\ref{fig:timing}b). However, it offers a simple test. We extrapolated the fast segments back to $r=0$ over the 1.1--1.5\,yr before the start of these segments (Figure~\ref{fig:timing}b). $F(t,r)$ gives ejection epochs of $2023.32^{+0.03}_{-0.07}$ for F1 and $2023.86^{+0.15}_{-0.37}$ for F2, and WISE gives $2023.27^{+0.06}_{-0.08}$ and $2023.69^{+0.13}_{-0.21}$. We also measured local speeds with straight-line fits to $r(t)$ of the WISE positions in five consecutive epochs (Appendix~\ref{app:wise}, Figure~\ref{fig:wise}c). The highest local speeds of F1 and F2 are 2.46 and 2.00\,mas\,yr$^{-1}$ ($\beta_{\rm app}=3.02$ and 2.46), and from the start of the fast segments they constrain ejection epochs to be $\approx$2023.47 and $\approx$2024.01. In contrast, the ejection epochs of E1, E2, E3 and the counterjet, extrapolated to $r=0$, are not related to any of the three GeV flares.

Compared with the GeV flares, F1 left the core at constant speed 0.03--0.08\,yr after the end of the 2022--2023 flare (2023.24), when the core began to brighten. F2 left the core in 2023.7--2023.9, outside any GeV flare but during the largest flare of the core (Figure~\ref{fig:timing}c). New VLBI components are generally accompanied by flares of the core that begin at their ejection \citep{Savolainen2002}, as in the flare--ejection sequences of blazars \citep{Jorstad2001}. The association of F2 with the core flare and of F1 with the end of the GeV flare therefore is consistent with disturbances that formed in the core, although it does not exclude disturbances that formed downstream. Downstream, such a disturbance can release its energy through shocks, reconnection or both. The TeV flux of 3C\,84 varied within $\approx$10\,h to a day \citep{MAGIC2018}, which limits the size of the emitter to $R\lesssim(0.5$--$1.2)\times10^{16}$\,cm if $\delta\leq4.6$ (Section~\ref{sec:kin}). This is $\approx$60--140 times smaller than our boxes. F1 and F2 therefore only mark the region that contains the emitter, for example a thin layer at the jet edge \citep{Giovannini2018} or a compact region around a fast spine \citep{Kovalev2026}.

The polarization supports such an interaction of a fast feature with slower material, at least for F2. After the merger, the fractional polarization of the merged feature was 2.1--4.2\%, higher than the 0.2--0.8\% (16--84\% range) of the core in the same images (0.3--0.7\% in 2015, \citealt{Kim2019}) and the $\approx1\%$ of the whole source \citep{Paraschos2026}. 
Thus, at the F1--F2 interaction site, either a shock compressed and ordered the magnetic field, or the emission region moved out from behind a foreground Faraday screen. Both cases agree with a fast flow that ran into slower material at 1.3--1.4\,pc (projected), such as M. The ambient medium may also be clumpy, and an interaction similar to the one that stopped C3 \citep{Kino2021} might have happened here. \citet{Hodgson2021} proposed such an interaction before for earlier GeV flares of 3C\,84.

Together, our data are consistent with a sequence for the three GeV flares (Figure~\ref{fig:timing}). (1) F1 left the core near the end of the 2022--2023 flare. (2) F2 left the core during the largest flare of the core. At that time, the GeV flux was only $\approx1.5$ times the median of 2020.0--2026.8, below our flare definition. (3) The brief 2025 flare began when F1 stopped at M (2025.02). (4) The 2026 flare began $\approx$0.4\,yr after the polarization of the merged feature increased, while the feature was still strongly polarized, which suggests compression.

However, this sequence has limitations. It does not explain every event. The ejection of F1 came only at the start of the increase before the largest core flare. M also became brighter, from 1.0 to 3.2\,Jy, and accelerated in 2023.82--2024.89, so that a contribution of M to the $\gamma$-ray emission cannot be excluded. In addition, the ejection epochs use the fastest segments alone, and their uncertainties are statistical only. If F1 and F2 were slower inside 2.3\,mas, they left the core earlier. For example, with a mean speed of 1.5--2.0\,mas\,yr$^{-1}$ inside 2.3\,mas, F1 left the core within the 2022--2023 GeV flare, and at the 0.70\,mas\,yr$^{-1}$ of E2 both features left it $\approx$2\,yr earlier. Moreover, the overlaps in time can arise by chance (Appendix~\ref{app:chance}). Only the stop of F1 overlaps a GeV flare within the 16--84\% range of its epoch, and the ejections of F1 and F2 do so only within their 2.5--97.5\% ranges. When the five events are given random epochs, at least one overlaps a flare in 55\% of the trials for the 16--84\% ranges, and three or more do so in 8.6\% of the trials for the 2.5--97.5\% ranges. The timing is therefore consistent with a connection but not significant by itself. Finally, our data end on 2026 July 5, so that they cannot show whether the core launched another disturbance during the 2026 event.

\section{Conclusions}

We found two new fast superluminal features in the jet of 3C\,84 with $F(t,r)$ and WISE, and the clusters of the CLEAN components show the same sequence of events. At their measured speeds, their extrapolated ejection epochs are near the end of the 2022--2023 GeV flare and during the largest radio flare of the core. F1 stopped at the onset of the 2025 GeV flare, and the 2026 flare began while the merged feature was strongly polarized. This timing is consistent with a connection, but with various statistical limits. Polarimetric VLBI monitoring, analyzed in the same way, can show whether the record flare of 2026 August--September in 3C\,84 launched another disturbance. 

\begin{acknowledgments}
Jae-Young Kim thanks the anonymous referee for constructive suggestions which helped improve this manuscript.
Jae-Young Kim is supported for this research by the National Research Foundation of Korea (NRF) grant funded by the Korean government (Ministry of Science and ICT, grant no. 2022R1C1C1005255, RS-2022-NR071771). This research was supported by the Korea Astronomy and Space Science Institute under the R\&D program (Project No. 2026-2-844-01/RS-2026-25587698) supervised by the Korea AeroSpace Administration. This work was supported by the InnoCORE program of the Ministry of Science and ICT (UNIST 1.260036.01). This study makes use of VLBA data from the VLBA-BU-BLAZAR and BEAM-ME programs (Boston University), funded by NASA through the \textit{Fermi} Guest Investigator Program. This research has made use of data from the MOJAVE database that is maintained by the MOJAVE team \citep{Lister2018}. This work used the \textit{Fermi}-LAT Light Curve Repository. The VLBA is an instrument of the National Radio Astronomy Observatory, a facility of the National Science Foundation operated by Associated Universities, Inc.
\end{acknowledgments}

\facilities{VLBA, Fermi}
\software{Difmap \citep{Shepherd1997}, WISE \citep{Mertens2015}, astropy, numpy, scipy}

\clearpage
\appendix
\onecolumngrid

\section{Details of the methods}\label{app:raw}
\setcounter{figure}{0}\renewcommand{\thefigure}{A\arabic{figure}}
\setcounter{table}{0}\renewcommand{\thetable}{A\arabic{table}}

\subsection{Imaging}
\begin{figure}[!htbp]
\centering
\includegraphics[width=\textwidth]{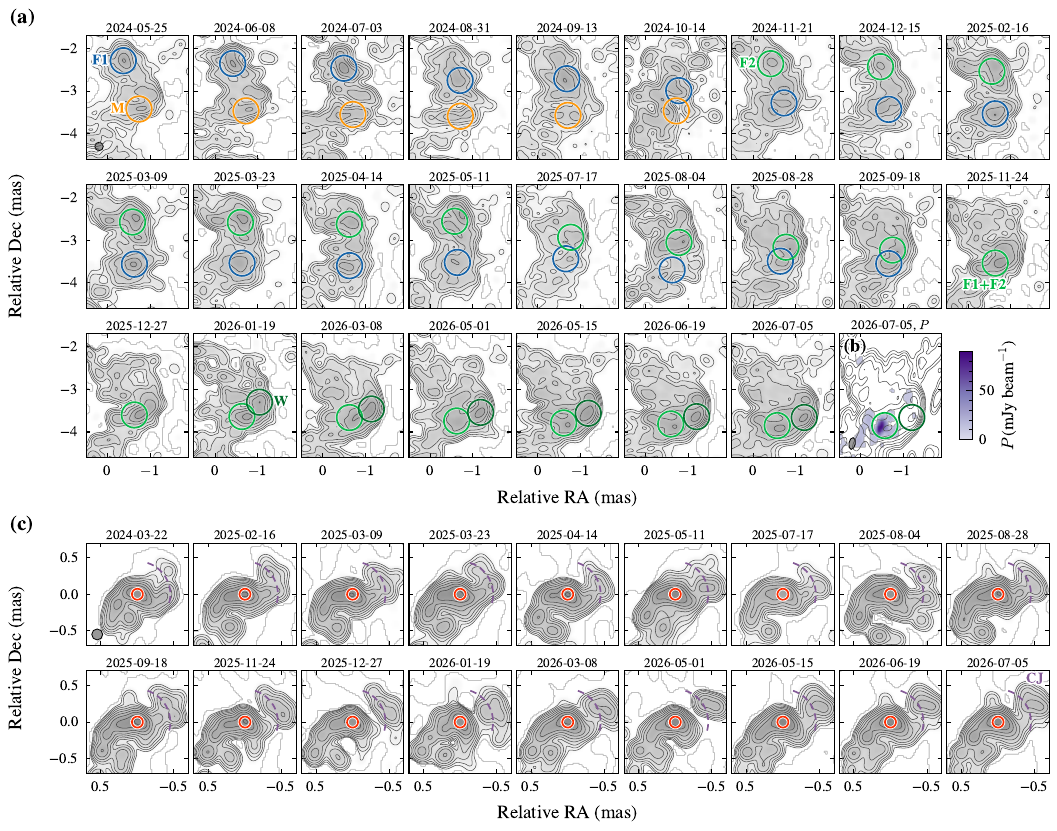}
\caption{The 43\,GHz images of 3C\,84 in time sequence, with the major features highlighted. (a) Stokes $I$ images of the jet south of the core at all 25 epochs of 2024.40--2026.51, restored with the 0.2\,mas beam (gray circle in the first panel, logarithmic gray scale, contours start at 10\,mJy\,beam$^{-1}$ and increase by factors of 2). The rings of 0.3\,mas radius mark the positions of F1 (blue), F2 (green) and M (orange) from $F(t,r)$ and of W (dark green) from WISE. Each name is written in the panel in which the feature is first seen, and the merged feature is labeled F1+F2. On 2025 September 18, F1 has no maximum in $F(t,r)$, and its ring marks the image maximum near the position of its fit. (b) Polarized intensity above $3\sigma_P$ at the last epoch, restored with a beam of $0.28\times0.15$\,mas (gray ellipse), together with the Stokes $I$ contours (from 5\,mJy\,beam$^{-1}$) and the rings of that epoch. (c) The nucleus on 2024 March 22 and at the 17 epochs of 2025.13--2026.51, restored with the 0.15\,mas beam (gray circle in the first panel, logarithmic gray scale, contours from 8\,mJy\,beam$^{-1}$). The ring marks the core, and the dashed arc is located at $r=0.45$\,mas in all panels, so that the outward motion of the counterjet (CJ) can be seen.}\label{fig:img}
\end{figure}

We restored each 43\,GHz image in Difmap from the calibrated visibilities and the archival CLEAN model. For each epoch, we first computed the residual map with natural weighting on a grid of $4096\times4096$ pixels of 0.02\,mas. We then restored the CLEAN components with circular Gaussian beams of 0.2 and 0.4\,mas and added the residual map. As the image noise, $\sigma_{\rm img}$, we used the rms of the residual map away from the source. Over the 64 epochs, $\sigma_{\rm img}$ has a median of 1.15\,mJy\,beam$^{-1}$ and a range of 0.53--2.94\,mJy\,beam$^{-1}$. In images restored with a 0.15\,mas beam, the nucleus showed two comparably bright peaks 0.1--0.3\,mas apart in 2020.0--2021.2 and 2024.9--2025.4, and we took the western peak as the core. We shifted each image so that the core is located at the origin of each map, and we took the mean of the shifted images as the stacked image. Figure~\ref{fig:img} shows the images of the jet and of the nucleus in time sequence.

\subsection{Ridge, boxes and time--distance diagrams}\label{app:boxes}
The ridge follows the brightest emission of a stacked image. We sliced the stacked image of the 0.4\,mas beam along circles around the core, with radii of 0.3--9.5\,mas in steps of 0.04\,mas. On each circle, we took the most prominent maximum as the ridge point at that radius, and we smoothed the resulting line over 0.1\,mas. Because the ridge is curved, its length to $r=9.5$\,mas is 10.9\,mas, 15\% more than $r$. Speeds measured along the ridge could therefore be $\approx$15\% higher on average than the radial speeds used here. 
We measured $F(t,r)$ in the image of each epoch restored with the 0.2\,mas beam, and not in a stacked image. The stacked image of the 0.4\,mas beam served only to define the ridge. The boxes along the ridge are 0.04\,mas long along the ridge and 0.6\,mas wide across it, and $F$ is the mean intensity in each box. The narrow side, one fifth of the 0.2\,mas beam, keeps the full resolution along the direction of motion, and the long side collects the emission up to 0.3\,mas on both sides of the ridge. We took the noise of $F$, $\sigma$, as $\sigma_{\rm img}$ multiplied by 0.65, a factor that accounts for the averaging of noise correlated within the beam. 

\begin{figure}[!htbp]
\centering
\includegraphics[width=\textwidth]{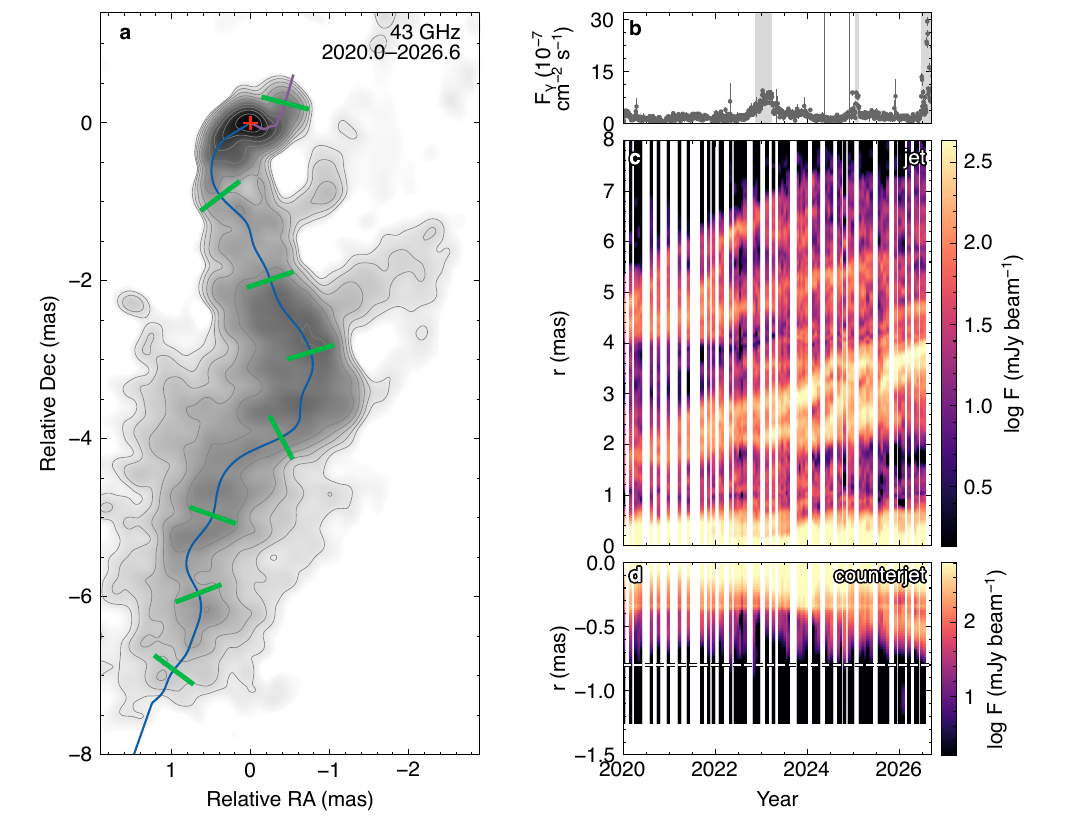}
\caption{As in Figure~\ref{fig:data}, at the observing epochs without interpolation. Each epoch is shown as a column of at most $\pm0.04$\,yr, and the time between epochs is left empty. Near $r=4$\,mas the ridge passes from the western branch of the jet to the main branch, which produces the horizontal edge in (c).}\label{fig:dataraw}
\end{figure}

\begin{figure}[!htbp]
\centering
\includegraphics[width=\textwidth]{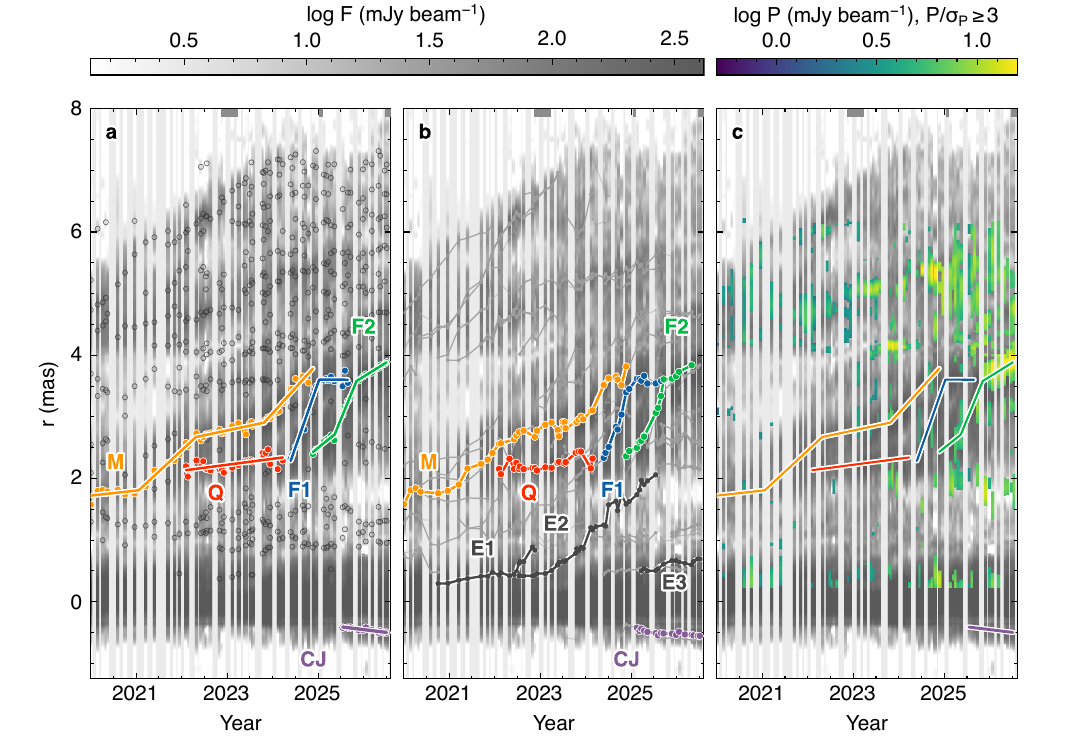}
\caption{As in Figure~\ref{fig:kin}, at the observing epochs without interpolation, shown as in Figure~\ref{fig:dataraw}.}\label{fig:kinraw}
\end{figure}

Figures~\ref{fig:dataraw} and \ref{fig:kinraw} show the time--distance diagrams of Figures~\ref{fig:data} and \ref{fig:kin} at the observing epochs, without the time interpolation used for display.
In these diagrams, we identified the features by visual inspection and selected the most reliable ones by their brightness and continuity. We also identified changes of speed by visual inspection and then accepted only those that passed the test of the Bayesian information criterion. We fitted $r(t)$ by unweighted least squares, so that all assigned maxima with their distances have the same weight. For the uncertainties, we resampled the assigned maxima of each feature with replacement 1000 times and fitted each sample again. We kept the epochs of the speed changes fixed. The intervals of these epochs and of the ejection epochs are from a second resampling, in which the epochs of the speed changes were fitted again in each sample. The intervals are therefore conditional on our identifications and do not include their uncertainty. When two features merged, the merged feature kept the name of the faster one. 

\begin{figure}[!htbp]
\centering
\includegraphics[width=\textwidth]{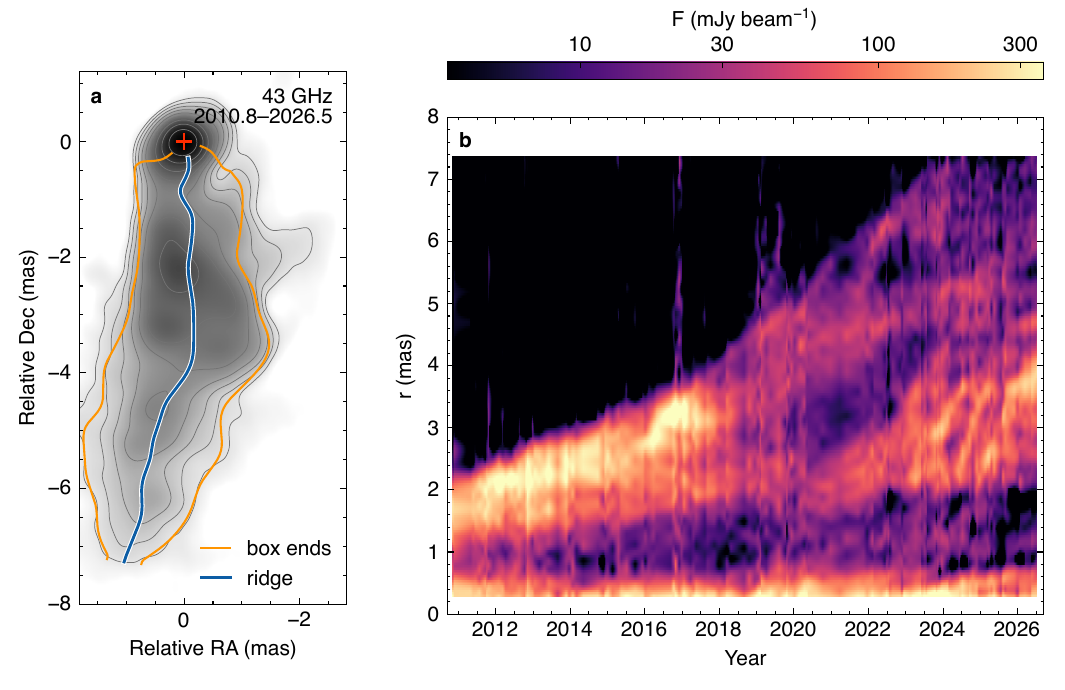}
\caption{A 43\,GHz $F(t,r)$ along a single ridge across the whole jet in 2010.8--2026.5. (a) Stacked image of the 140 epochs (circular 0.4\,mas beam, logarithmic gray scale, contours start at 0.2\% of the peak and increase by factors of 2), with the ridge (blue) in the middle between the edges of the jet (10\% of the maximum on circles around the core) and the ends of the boxes (orange), to $r=7.3$\,mas. (b) $F(t,r)$ along this ridge as the mean intensity in arcs of 0.04\,mas in $r$ between the edges of the jet (at least 0.6\,mas long), in the images restored with the 0.2\,mas beam. The diagram is interpolated linearly in time between consecutive epochs separated by less than 1\,yr, and longer gaps are left empty. Two epochs (2017 February 4 and 2018 May 11) are not used because their archival CLEAN models do not reproduce the visibilities.}\label{fig:global}
\end{figure}

We also checked that the features do not depend on the choice of the ridge or of the epochs. For this, we made another $F(t,r)$ diagram from the images of 140 epochs of 3C\,84 at 43\,GHz from the BEAM-ME database since 2010.8. On circles around the core in the stacked image of these epochs, we took the edges of the jet where the intensity falls below 10\% of its maximum on the circle, and a single ridge in the middle between them (Figure~\ref{fig:global}a). Along this ridge, we measured $F$ in arcs at steps of 0.04\,mas in $r$, which extend across the whole jet between its edges. C3 and the later features appear again as inclined bands in this diagram (Figure~\ref{fig:global}b). 

\FloatBarrier
\subsection{Counterjet}\label{app:cj}
The counterjet appears in the stacked image as a north-western extension from the core. Because the maxima along this ridge could have been affected by the core, we first used visual inspection to guide a manual definition of a ridge line that follows the local maxima along this extension. We then moved each point of the ridge line to the brightest position within 0.06\,mas across the line, which resulted in the counterjet ridge. Along this ridge, we measured $F$ in the same $0.04\times0.6$\,mas boxes as on the jet side.
Close to the core, these boxes reach into the wing of the core. There, the counterjet ridge bends at $r=-0.34$\,mas, and the maxima stayed at this bend until 2025.5. We therefore fitted the motion only to the maxima after 2025.5. These maxima are located at $r=-0.42$ to $-0.50$\,mas, two to three beams away from the core in the east--west direction, so that the feature is not strongly blended with the core. Because this range is short, we also tested the choice of the core and measured the motion with WISE and two other methods, which we describe below.

The core, the reference of all position measurements, is located in the images restored with a circular beam of 0.15\,mas (Figure~\ref{fig:img}c). This beam is as wide as the beam of the data in the east--west direction with uniform weighting (median 0.14\,mas, and 0.19\,mas with natural weighting), along which the counterjet is also separated from the core. We took the intensity peak of the nucleus as the core, and the western peak when two comparably bright peaks were present.
We also tested reliability of the choice of the core using the jet at $\gtrsim$1\,mas, whose position should change only smoothly with time. In the epochs in which the eastern nuclear peak was the brighter one, taking this peak as the reference displaces the jet by $\approx$0.2\,mas with respect to a later epoch in which the core is unambiguous. With the western peak as the reference, the jet stays in place.

\begin{figure}[!htbp]
\centering
\includegraphics[width=\textwidth]{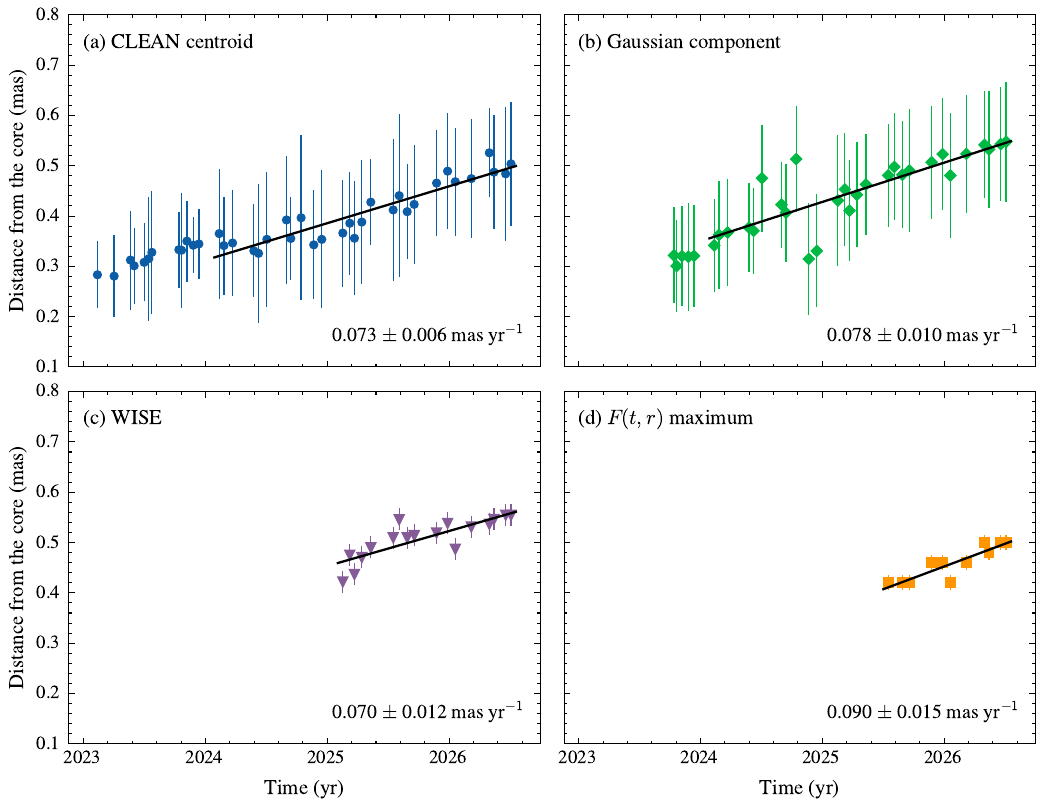}
\caption{Distance of the counterjet from the core as a function of time from 2023, measured with the four methods. Panel (a) shows the centroid of the CLEAN components, and the error bars are the standard deviation of the component positions. Panel (b) shows the Gaussian component in the 33 epochs from 2023.78, in which the fit is not limited by its bounds, and the error bars are its standard deviation (FWHM/2.355). Panels (c) and (d) show the WISE positions and the $F(t,r)$ maxima used for the speed, and the error bars are the rms scatter about the fitted line. The black lines are the fits of Table~\ref{tab:cj}, and in (a) and (b) they are the fits over 28 epochs.}\label{fig:cjdist}
\end{figure}

In the images with the 0.2\,mas beam, emission is present on the counterjet side in all epochs. In addition to $F(t,r)$ and WISE, we located this emission with two other methods. The first is the flux-weighted centroid of the CLEAN components above $3\sigma_{\rm img}$ at $r=0.25$--1.0\,mas and position angles of 230$^\circ$--360$^\circ$, which does not depend on the restoring beam. The second is a circular Gaussian component fitted in the image plane together with elliptical Gaussian components for the nucleus.
We fitted straight lines to the distances from the core (Figure~\ref{fig:cjdist} and Table~\ref{tab:cj}). The CLEAN centroid and the Gaussian component moved outward by $\approx$0.2\,mas after $\approx$2024, whereas the emission did not move before. After 2025, $F(t,r)$ and WISE show the same motion. In all four methods, a straight line describes the positions better than a constant distance. We also repeated the CLEAN centroid with an inner limit of 0.30\,mas instead of 0.25\,mas, which gives $0.078\pm0.009$\,mas\,yr$^{-1}$ over the 17 epochs and $0.070\pm0.005$\,mas\,yr$^{-1}$ over the 28 epochs. The core was brightest in 2023.78--2024.11. In these six epochs, the CLEAN centroid stayed at 0.33--0.37\,mas, within 0.05\,mas of its mean distance in 2020.0--2023.7 (0.32\,mas). In the three epochs of the fitted interval with the brightest core (8.4--9.8\,Jy), it was within 0.04\,mas of the fitted line.

In summary, we confirm that emission is present on the counterjet side in all epochs, but it moved outward only after $\approx$2024. Thus, either the motion is a pattern, or the counterjet moved before as well but was hidden, which is possible if the foreground absorber is clumpy.

\begin{table}[!htbp]
\centering
\caption{Speed of the counterjet measured with the four methods. The uncertainties are the $1\sigma$ errors of the least-squares fits. The displacement is the change of the fitted line over the fitted epochs, and $\Delta$BIC is the Bayesian information criterion of a constant distance minus that of the straight line.}\label{tab:cj}
\begin{tabular}{llccccc}
\hline\hline
Method & Epochs & $N$ & Speed & Significance & Displacement & $\Delta$BIC \\
 & (yr) & & (mas\,yr$^{-1}$) & ($\sigma$) & (mas) & \\
\hline
$F(t,r)$ maximum & 2025.54--2026.51 & 11 & $0.090\pm0.015$ & 6.0 & 0.09 & 15 \\
WISE & 2025.13--2026.51 & 17 & $0.070\pm0.012$ & 5.7 & 0.10 & 17 \\
CLEAN centroid & 2025.13--2026.51 & 17 & $0.100\pm0.010$ & 9.9 & 0.14 & 31 \\
Gaussian component & 2025.13--2026.51 & 17 & $0.082\pm0.008$ & 10.2 & 0.11 & 32 \\
\hline
CLEAN centroid & 2024.11--2026.51 & 28 & $0.073\pm0.006$ & 11.9 & 0.18 & 49 \\
Gaussian component & 2024.11--2026.51 & 28 & $0.078\pm0.010$ & 7.5 & 0.19 & 29 \\
\hline
\end{tabular}
\end{table}

\subsection{WISE}
We ran WISE with the decomposition scales of 0.16, 0.32, 0.64 and 1.28\,mas, with the noise at each scale estimated from the residual maps. In the cross-identification between epochs, we allowed displacements that correspond to speeds of up to 3\,mas\,yr$^{-1}$. We repeated the analysis with ten combinations of matching tolerance, direction filter and detection threshold (4, 8, 15 and 30 times the noise), and we kept the tracks found in at least seven runs, so that no track depends on a single setting. We regard a track as found in another run if at least 70\% of its positions are recovered within 0.06\,mas for the same epoch.
In addition, we used only detections where the image peak close to the WISE position exceeds $5\sigma_{\rm img}$ of that epoch. 
A WISE detection then matches a maximum of $F(t,r)$ if it is located in the same $F(t,r)$ box along the ridge, within 0.06\,mas in $r$, at the same epoch. 

For the two-dimensional motions, we separately fitted straight lines to the right ascension and declination of the matched detections in each segment of $r(t)$, except for the fast segment of F2 (Table~\ref{tab:kin}). Figure~\ref{fig:kin}b shows the WISE tracks found at the 0.16 and 0.32\,mas scales. 
Appendix~\ref{app:wise} shows all WISE detections and tracks of one of the ten runs, without our identifications of features in $F(t,r)$.

\subsection{Polarimetry}
\begin{figure}[!htbp]
\centering
\includegraphics[width=0.85\textwidth]{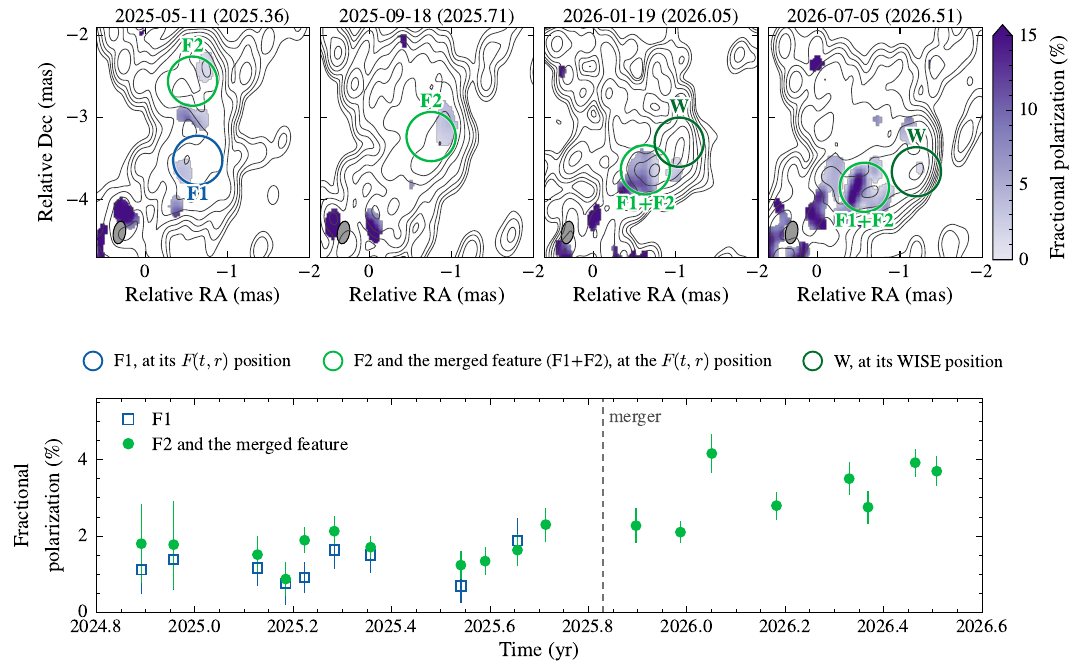}
\caption{Fractional linear polarization around F1 and F2 at 43\,GHz. The top panels show two epochs before the merger and two epochs after it, and the gray ellipse is the restoring beam ($0.28\times0.15$\,mas). The color shows $P/I$ where $P\geq3\sigma_P$ and $I\geq5\sigma_{\rm img}$, and the contours are Stokes $I$ (starting at 5\,mJy\,beam$^{-1}$ and increasing by factors of 2). The rings of 0.3\,mas radius mark F1 and F2 at their $F(t,r)$ positions and W at its WISE position. The bottom panel shows $P/I$ in the $0.6\times0.6$\,mas boxes from 2024.8, including the epochs with $P<3P_{\rm rms}$. The error bars are the noise of $P$ divided by $I$.}\label{fig:polfrac}
\end{figure}

We imaged Stokes $Q$ and $U$ in Difmap from the public, fully calibrated VLBA 43\,GHz visibilities with natural weighting. For Stokes $Q$ and $U$, we placed CLEAN windows of 0.4\,mas boxes around the Stokes $I$ CLEAN components of at least 2\,mJy. We CLEANed $Q$ and $U$ softly, so that noise was not CLEANed, with 300 iterations at a loop gain of 0.03 and then down to three times the residual rms. We restored the $Q$ and $U$ images with the beam of the archive Stokes $I$ images, which is $0.28\times0.15$\,mas at a position angle of $-10^\circ$ in all epochs, and added the residuals. $P/I$ uses these $I$, $Q$ and $U$ images. For the image noise in polarized intensity, $\sigma_P$, we adopted the mean of the rms of the $Q$ and $U$ residual maps away from the source, and we obtained the noise in the boxes, $P_{\rm rms}$, from it in the same way as $\sigma$ from $\sigma_{\rm img}$ (Appendix~\ref{app:boxes}). We integrated $I$, $Q$ and $U$ over the same $0.6\times0.6$\,mas boxes as the total flux density of kinematic features, computed $P_{\rm obs}=(Q^2+U^2)^{1/2}$ from the integrated $Q$ and $U$, debiased it as $P=(P_{\rm obs}^2-P_{\rm rms}^2)^{1/2}$, and computed $P/I$.  We did not further analyze the EVPAs in this work, because their interpretation could be complicated owing to additional effects such as Faraday rotation. 
We find that $P/I$ of the core has a median of 0.4\% (16--84\% range 0.2--0.8\%) over the 64 epochs, much lower than the 2.1--4.2\% of the merged feature of F1 and F2. 
Figure~\ref{fig:polfrac} additionally shows $P/I$ of F1 and F2 before and after the merger. The $P/I$ of F1 was at most 1.9\% before the merger, and that of the merged feature increased up to 4.2\% after the merger.

\FloatBarrier
\section{VLBA data at 15\,GHz}\label{app:15}
\setcounter{figure}{0}\renewcommand{\thefigure}{B\arabic{figure}}

\begin{figure}[!htbp]
\centering
\includegraphics[width=\textwidth]{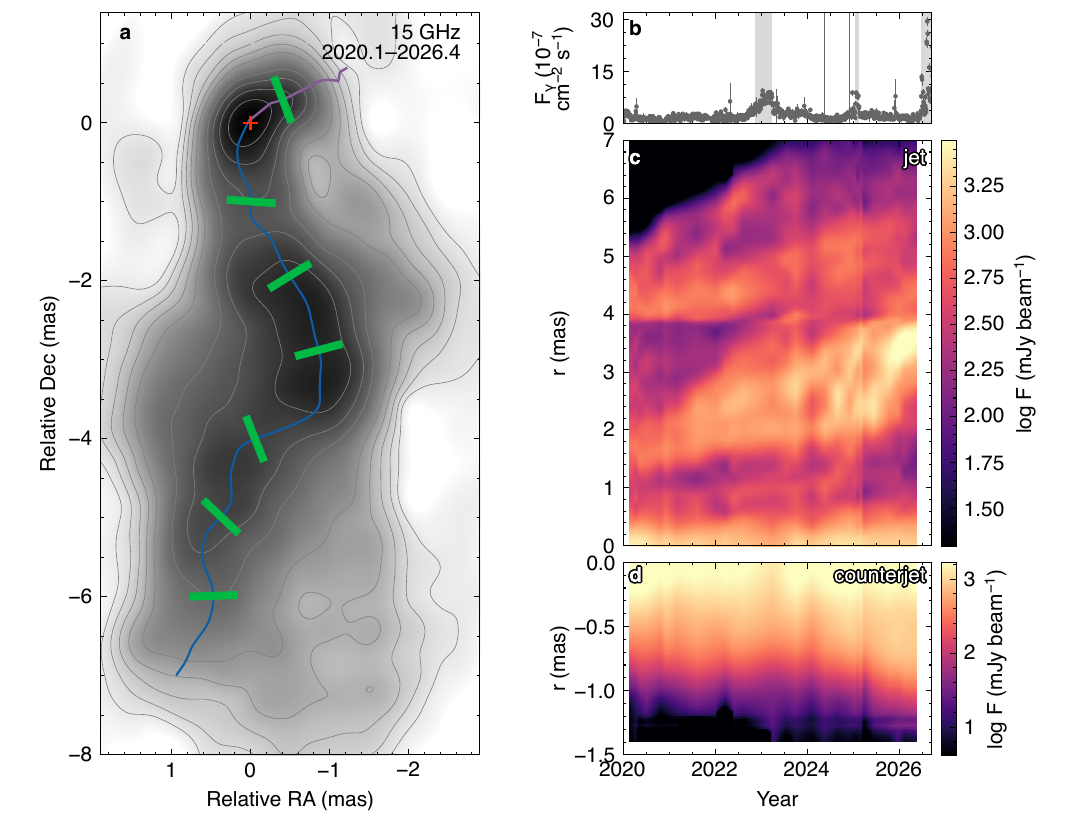}
\caption{The 15\,GHz data, shown as in Figure~\ref{fig:data} for comparison only. (a) Stacked Stokes $I$ image of the 28 MOJAVE epochs of 2020.13--2026.35 (circular 0.4\,mas beam, logarithmic gray scale, contours start at 0.1\% of the peak and increase by factors of 2), with the 15\,GHz jet ridge (blue, to $r=7$\,mas, beyond which no ridge can be defined), counterjet ridge (purple), core (red cross) and example boxes (green) of $0.08\times0.6$\,mas. (b) \textit{Fermi}-LAT flux as in Figure~\ref{fig:data}b. (c) $F(t,r)$ along the 15\,GHz jet ridge, where $r$ is the distance from the 15\,GHz core. The horizontal edge near $r=4$\,mas has the same origin as in Figure~\ref{fig:dataraw}c. (d) The counterjet side ($r<0$), with its own color scale. The stacked image stays above $3\sigma$ along the whole sampled counterjet ridge, so that no end is marked. Panels (c) and (d) are interpolated linearly in time for display.}\label{fig:data15}
\end{figure}

For comparison at a second frequency, we used 28 epochs of VLBA 15\,GHz observations from the MOJAVE program \citep{Lister2018}, obtained in 2020.13--2026.35. We imaged, aligned and stacked them in the same way as the 43\,GHz images, with a common circular restoring beam of 0.4\,mas, and took the northernmost peak as the 15\,GHz core. Figure~\ref{fig:data15} shows the 15\,GHz data in the same way as Figure~\ref{fig:data} shows the 43\,GHz data. We did not fit the 15\,GHz data, but bright bands at $r\approx2$--4\,mas follow the major features F1, F2, M and Q.

\clearpage
\section{Definitions of the GeV flares}\label{app:gev}
\setcounter{figure}{0}\renewcommand{\thefigure}{C\arabic{figure}}
\setcounter{table}{0}\renewcommand{\thetable}{C\arabic{table}}

\begin{figure}[!htbp]
\centering
\includegraphics[width=\textwidth]{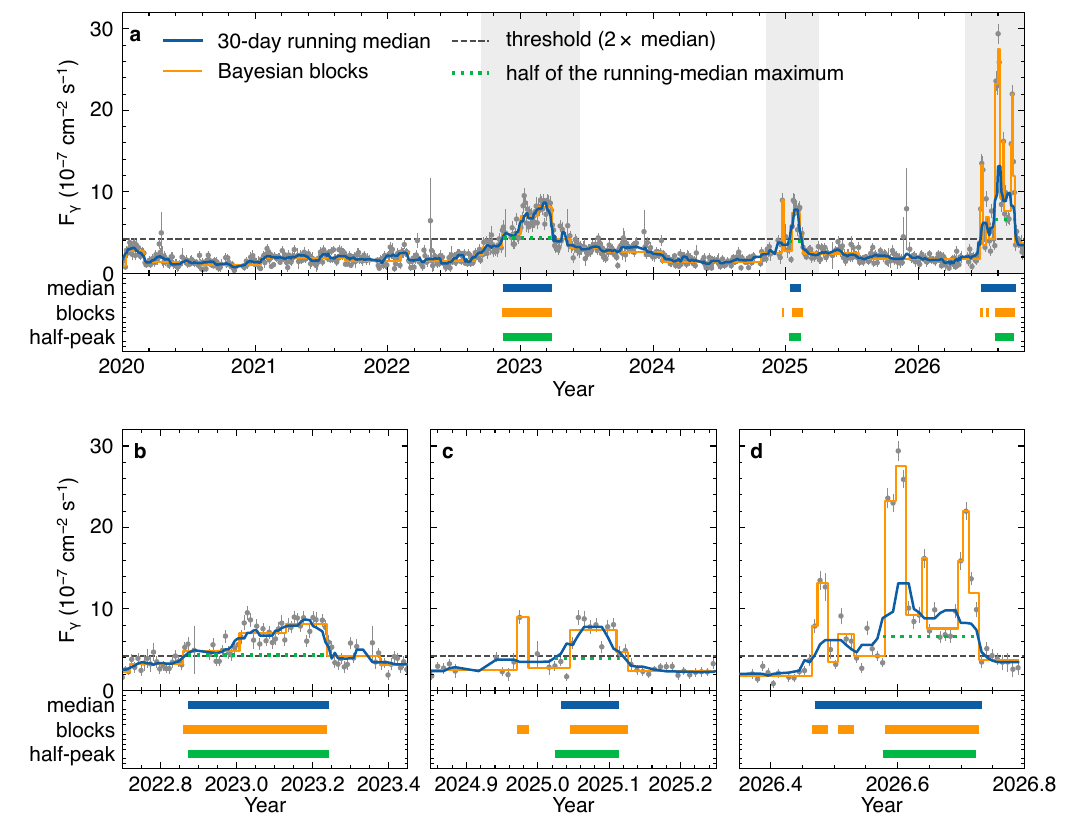}
\caption{Definitions of the GeV flares. (a) \textit{Fermi}-LAT flux (0.1--100\,GeV, 3-day bins, gray) with the 30-day running median (blue), the Bayesian blocks (orange), the flare threshold of Section~\ref{sec:data} (dashed) and half of the maximum of the running median in each flare (green dotted). The bars below the panel mark the flares by the running median, the Bayesian blocks and the half-peak intervals. Gray bands mark the intervals of panels (b)--(d). (b)--(d) The flares of 2022--2023, 2025 and 2026, enlarged.}\label{fig:gev}
\end{figure}

Our definition of a GeV flare (Section~\ref{sec:data}) uses the 30-day running median of the \textit{Fermi}-LAT light curve. Intervals shorter than 0.03\,yr are not counted as flares. 
We compared it with two other definitions (Figure~\ref{fig:gev}). With Bayesian blocks \citep{Scargle2013}, a flare is a series of adjacent blocks with levels above the same threshold. As for half-peak intervals \citep{Nalewajko2013}, we took the interval around the maximum of the running median in each flare in which the running median stayed above half of that maximum. For the 2022--2023 and 2025 flares, the three definitions result in basically the same intervals within 0.02\,yr. The Bayesian blocks include in addition a single 3-day bin above the threshold on 2024 December 22. For the 2026 flare, the first Bayesian blocks above the threshold begin at 2026.47, as the running median does. However, two short blocks in 2026.49--2026.51 and 2026.53--2026.58 are below the threshold, so that the longest interval above it begins at 2026.58, the onset of the half-peak interval. All three definitions end the 2026 flare at 2026.72--2026.73. The choice of definition therefore changes only the onset of the 2026 flare, by 0.11\,yr.

\clearpage\onecolumngrid
\section{WISE without our identifications}\label{app:wise}
\setcounter{figure}{0}\renewcommand{\thefigure}{D\arabic{figure}}

\begin{figure}[!htbp]
\centering
\includegraphics[width=\textwidth]{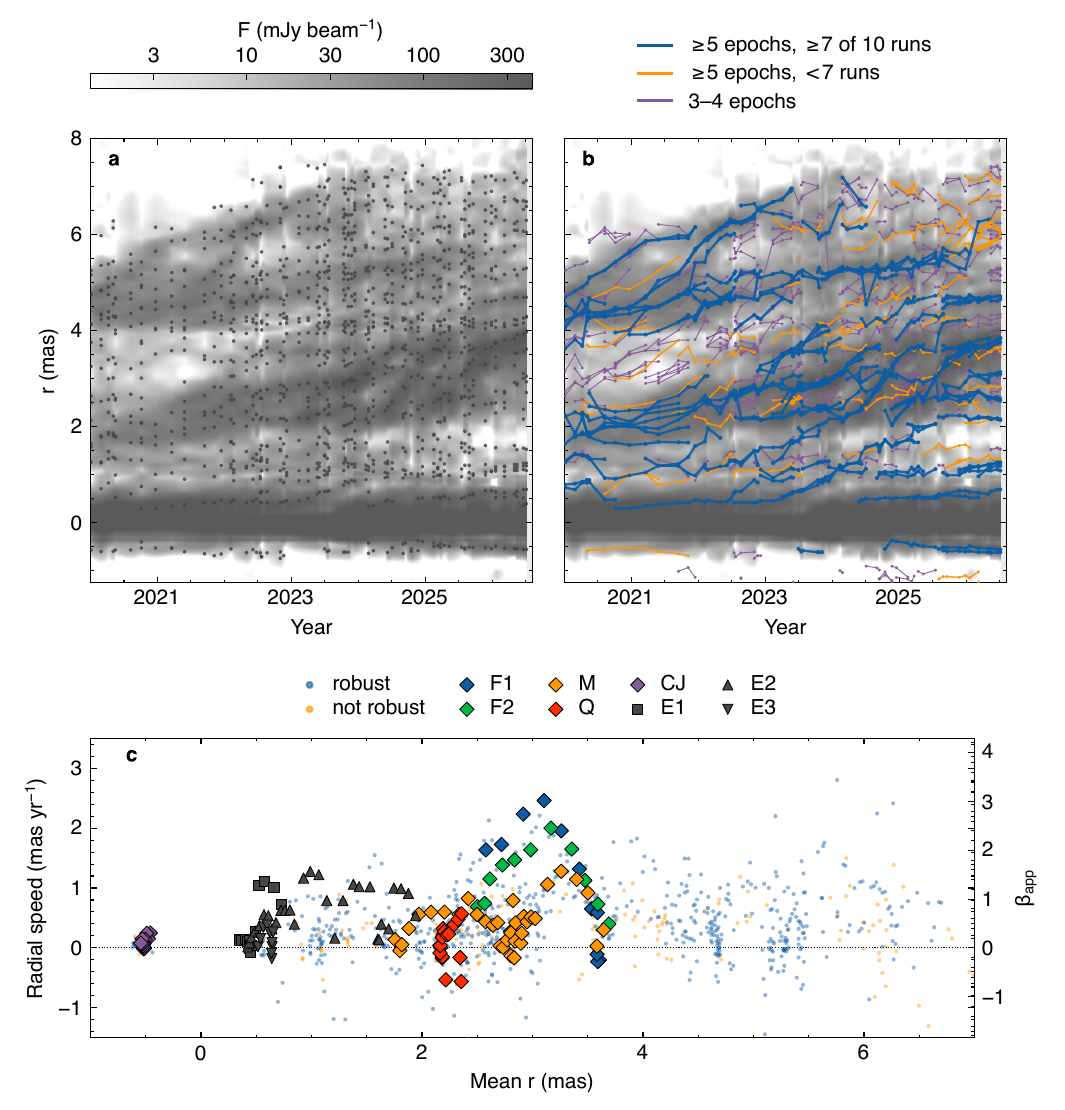}
\caption{ WISE results at 43\,GHz in 2020.0--2026.6 without our identifications, from one of the ten WISE runs. (a) $F(t,r)$ as in Figure~\ref{fig:data}c,d, with all WISE detections at the 0.16\,mas scale inside the boxes along the jet and counterjet ridges whose image peak exceeds five times the noise (dark gray dots, 1329 detections, 64 of them on the counterjet side). (b) All 530 tracks of this run, the associations of WISE detections over at least three epochs. Blue lines are the 120 tracks of at least five epochs found in at least seven of ten runs, orange lines the 71 tracks of at least five epochs found in fewer runs, and purple lines the 339 tracks of three or four epochs. (c) Local radial speed in windows of five consecutive epochs against the mean distance from the core in the window, for the blue and orange tracks of panel (b) (768 and 156 windows), and for F1, F2, M, Q, the counterjet (from 2025.0), E1, E2 and E3 from their WISE positions (larger symbols), with $\beta_{\rm app}$ on the right axis. Speeds on the counterjet side are positive outward. The detections and tracks at the core are not shown, because the core is the reference of all positions.}\label{fig:wise}
\end{figure}

\begin{figure}[!htbp]
\centering
\includegraphics[width=3.4in]{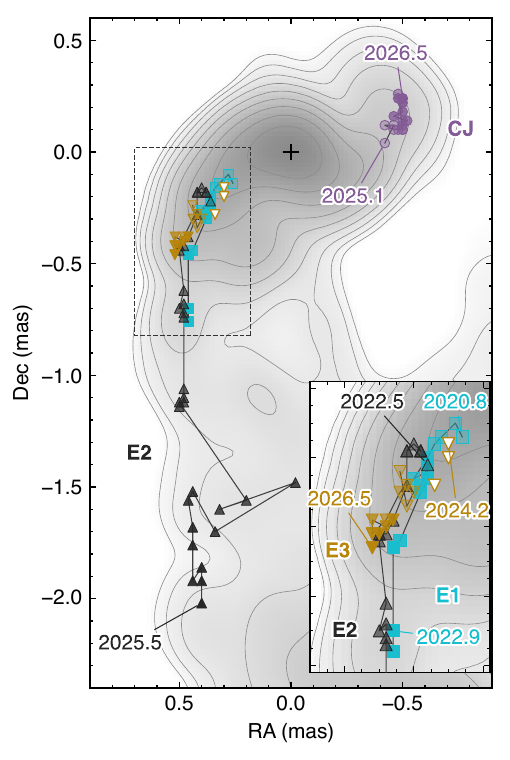}
\caption{WISE positions near the core at 43\,GHz, shown as in Figure~\ref{fig:wise2d}a--d, of E1 (squares), E2 (triangles), E3 (inverted triangles, open for the three detections of 2024 outside any track) and the counterjet (CJ, circles, from 2025.0) on the stacked image of 2020.0--2026.6. Opacity increases with time, and the first and last epochs are written next to the positions. The cross marks the core. The map includes the whole track of E2 out to $r=2.06$\,mas, and the inset shows the region in the dashed box at 1.55 times the scale.}\label{fig:nearcore}
\end{figure}

Here we show what WISE finds in the 43\,GHz images on its own, without our identifications of features in $F(t,r)$ (Figure~\ref{fig:wise}), and the positions of the near-core features E1, E2 and E3 (Figure~\ref{fig:nearcore}).
The WISE tracks follow M, Q and the counterjet, whose track covers 17 epochs since 2025.0. Section~\ref{sec:res} gives the number of $F(t,r)$ maxima with a WISE detection for each feature. 
For F1 and F2, the WISE detections sometime include slower emission near them, because these features moved by 0.15--0.18\,mas between consecutive monthly epochs. The WISE detections of the counterjet are located 0.04--0.09\,mas farther from the core than its maxima in $F(t,r)$. The speed of the counterjet is $0.070\pm0.012$\,mas\,yr$^{-1}$ over its 17 epochs (Table~\ref{tab:cj}). Fits that start at later epochs, from 2025.22 to 2025.99, use 15 to 7 epochs and result in 0.03--0.08\,mas\,yr$^{-1}$ with uncertainties of 0.01--0.04\,mas\,yr$^{-1}$.

Near the core, WISE tracked three additional features that were not identified in $F(t,r)$, which we name E1, E2 and E3 (E for ejection). They moved out of the same position, at $r\approx0.4$\,mas and a position angle of 115$^\circ$--120$^\circ$ from the core (Figures~\ref{fig:kin}b and \ref{fig:nearcore}). E1 first stayed at this position until $2022.31^{+0.06}_{-0.31}$, and E2 from 2022.54 until $2023.16\pm0.02$. They then moved out at $0.87^{+0.10}_{-0.28}$ and $0.70^{+0.02}_{-0.01}$\,mas\,yr$^{-1}$ ($\beta_{\rm app}=1.07$ and 0.86), E1 to $r=0.84$\,mas by 2022.89 and E2 to $r=2.06$\,mas by 2025.54. E3 was tracked from 2025.22 and moved to $r=0.69$\,mas by 2026.51 at $0.14\pm0.02$\,mas\,yr$^{-1}$ ($\beta_{\rm app}=0.17$, Table~\ref{tab:kin}). These speeds are all lower than those of F1 and F2 in their fast segments and comparable to those of M. The stationary-then-moving model of E1 and E2 fits their WISE positions better than a straight line, with a Bayesian information criterion lower by 15 for E1 and 35 for E2. 

The feature W (Section~\ref{sec:res}) had peak intensities of 0.6--1.0\,Jy\,beam$^{-1}$. It moved at $0.82\pm0.06$\,mas\,yr$^{-1}$ toward a position angle of 204$^\circ$ in its WISE positions, and at $0.49\pm0.07$\,mas\,yr$^{-1}$ toward 222$^\circ$ in the image maxima (Figure~\ref{fig:wise2d}b). W can be F2 on its own path through the jet and the surrounding medium, or a shock that propagated there. With six epochs, we cannot clearly distinguish between them.

\clearpage
\section{Clusters of the CLEAN components}\label{app:cc}
\setcounter{figure}{0}\renewcommand{\thefigure}{E\arabic{figure}}
\setcounter{table}{0}\renewcommand{\thetable}{E\arabic{table}}

\begin{figure}[!ht]
\centering
\includegraphics[width=\textwidth]{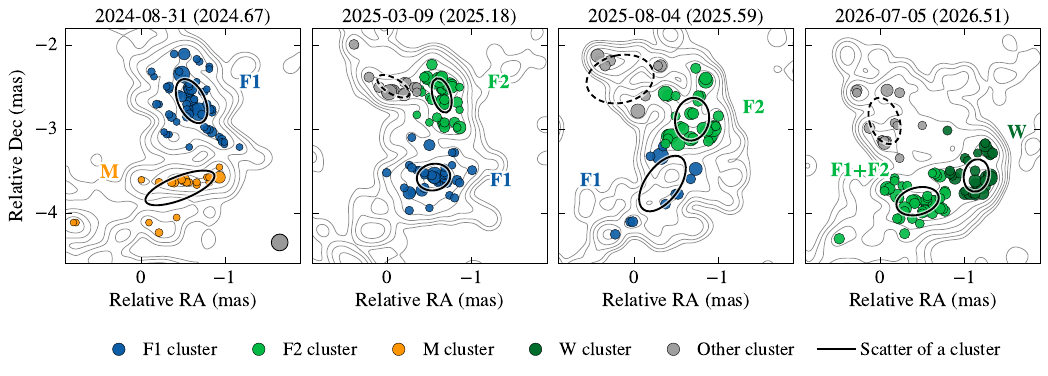}
\caption{Examples of the clustering of the CLEAN components at four epochs. The filled circles show the brightest 5\% of the CLEAN components at 2.0--4.5\,mas from the core, and the area of each circle is proportional to its flux density. The colors show the clusters identified with F1 (blue), F2 (green), M (orange) and W (dark green), and the gray circles belong to clusters that are not identified with these features. Each ellipse shows the flux-weighted $1\sigma$ scatter of the component positions around the centroid of its cluster, and it is dashed for the clusters that are not identified with these features. The contours show the Stokes $I$ images restored with the 0.2\,mas beam (gray circle in the first panel, contours start at 10\,mJy\,beam$^{-1}$ and increase by factors of 2). In the last panel, the cluster labeled F1+F2 is the merged feature.}\label{fig:ccex}
\end{figure}

In order to verify the identification of F1 and F2, we also performed an additional test with the CLEAN components by clustering them based on the positions and flux densities of the components. In each of the 25 epochs of 2024.40--2026.51, we took the CLEAN components at 2.0--4.5\,mas from the core and kept the brightest 5\% components only, which corresponds to 39--101 components per epoch. We grouped them into clusters by their positions with a k-means clustering algorithm, weighted by their flux densities, and treated each epoch separately. 
Afterwards, we named the clusters following the features of Section~\ref{sec:res}, based on  their positions and by inspection of the CLEAN images themselves. 
As a result, 22 epochs have three clusters, two epochs have two and one epoch has four. Figure~\ref{fig:ccex} shows examples of the clusters at four epochs.

\begin{figure}[!htbp]
\centering
\includegraphics[width=\textwidth]{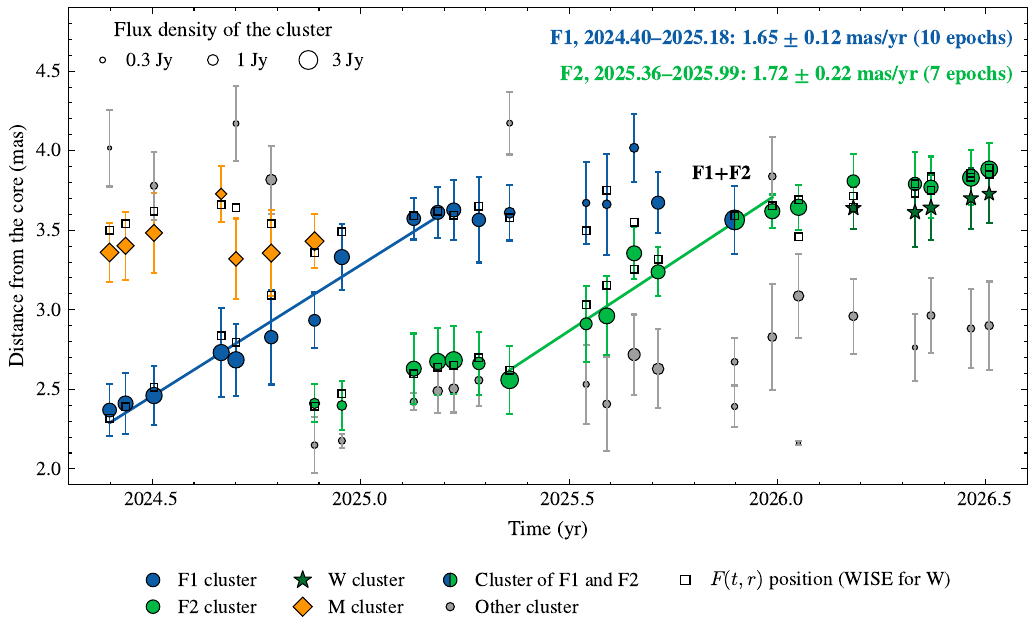}
\caption{Distance of the centroids of the CLEAN clusters from the core as a function of time in 2024.40--2026.51. The colors are those of the features in Figure~\ref{fig:kin}. The area of each symbol is proportional to the flux density of its cluster, and the error bars are the flux-weighted scatter of the component positions in $r$. The open squares show the positions of the same features in $F(t,r)$, and the WISE positions for W. The lines are the fits of Table~\ref{tab:cc}, and the half-colored circle at 2025.90 is the cluster identified with both F1 and F2.}\label{fig:cc}
\end{figure}

The clusters show the same sequence of events as $F(t,r)$ (Figure~\ref{fig:cc}; the images of these epochs are shown in Figure~\ref{fig:img}a). Moreover, over the epochs of Table~\ref{tab:cc}, the speeds of F1 and F2 from the clusters, from $F(t,r)$ and from WISE agree within their uncertainties. These epochs extend from the start of each fast segment to the second epoch after its end, so that the speeds are lower than those of the fast segments alone (Table~\ref{tab:kin}).

\begin{table}[!htbp]
\centering
\caption{Speeds of F1 and F2 in mas\,yr$^{-1}$, measured from the centroids of the CLEAN clusters, from the $F(t,r)$ maxima and from the WISE positions. The three speeds of each feature were fitted over the same epochs, and the uncertainties are the $1\sigma$ errors of the least-squares fits. WISE did not detect the feature in one epoch of each interval.}\label{tab:cc}
\begin{tabular}{llcccc}
\hline\hline
Feature & Epochs (yr) & $N$ & CLEAN clusters & $F(t,r)$ maximum & WISE \\
\hline
F1 & 2024.40--2025.18 & 10 & $1.65\pm0.12$ & $1.78\pm0.12$ & $1.73\pm0.11$ \\
F2 & 2025.36--2025.99 & 7 & $1.72\pm0.22$ & $1.61\pm0.13$ & $1.31\pm0.34$ \\
\hline
\end{tabular}
\end{table}

\clearpage\onecolumngrid
\section{Kinematic fits}\label{app:all}

Table~\ref{tab:kin} lists the kinematics of the features in the main text, from the $F(t,r)$ and WISE methods.

\setcounter{figure}{0}\renewcommand{\thefigure}{F\arabic{figure}}
\setcounter{table}{0}\renewcommand{\thetable}{F\arabic{table}}

\startlongtable
\begin{deluxetable*}{lcccccccc}
\tablewidth{\textwidth}
\tablecaption{Kinematics of the 43\,GHz features in 2020--2026\label{tab:kin}}
\tablehead{\colhead{Feature} & \colhead{Interval} & \colhead{$N$} & \colhead{$r$ (mas)} & \colhead{$\mu_r$ (mas\,yr$^{-1}$)} & \colhead{$\beta_{\rm app}$} & \colhead{$\mu_{\rm W}$ (mas\,yr$^{-1}$)} & \colhead{$\Phi_{\rm W}$ ($^\circ$)} & \colhead{$\mu_{r,{\rm W}}$ (mas\,yr$^{-1}$)}}
\startdata
F1 fast & 2024.40--2025.03 & 8 & 2.29--3.60 & $2.10^{+0.06}_{-0.05}$ & 2.58 & $2.02\pm0.15$ & 193 & $2.03\pm0.13$ \\
F1 stationary & 2025.03--2025.66 & 8 & 3.60--3.60 & $0.00^{+0.13}_{-0.14}$ & 0.00 & $0.26\pm0.13$ & 306 & $-0.11\pm0.09$ \\
F2 1 & 2024.89--2025.37 & 7 & 2.43--2.71 & $0.59\pm0.13$ & 0.73 & $0.97\pm0.07$ & 230 & $0.78\pm0.07$ \\
F2 fast & 2025.37--2025.85 & 4 & 2.71--3.58 & $1.80^{+0.10}_{-0.11}$ & 2.22 & $1.70\pm0.16$ & 192 & $1.71\pm0.13$ \\
F2 late & 2025.85--2026.51 & 8 & 3.58--3.88 & $0.46^{+0.03}_{-0.03}$ & 0.56 & $0.61\pm0.07$ & 156 & $0.50\pm0.07$ \\
M 1 & 2020.01--2021.06 & 8 & 1.72--1.81 & $0.08^{+0.07}_{-0.11}$ & 0.10 & $0.19\pm0.19$ & 130 & $0.10\pm0.11$ \\
M 2 & 2021.06--2022.32 & 7 & 1.81--2.67 & $0.69\pm0.04$ & 0.84 & $0.79\pm0.13$ & 220 & $0.66\pm0.07$ \\
M 3 & 2022.32--2023.82 & 18 & 2.67--2.91 & $0.16\pm0.02$ & 0.19 & $0.22\pm0.03$ & 242 & $0.15\pm0.04$ \\
M 4 & 2023.82--2024.89 & 12 & 2.91--3.79 & $0.82^{+0.07}_{-0.06}$ & 1.01 & $1.01\pm0.10$ & 158 & $0.81\pm0.09$ \\
Q 1 & 2022.10--2024.22 & 25 & 2.13--2.34 & $0.10\pm0.03$ & 0.12 & $0.11\pm0.03$ & 218 & $0.10\pm0.03$ \\
CJ & 2025.54--2026.51 & 11 & $-0.42$ to $-0.50$ & $0.090\pm0.008$ & 0.111 & $0.11\pm0.02$ & 340 & $0.07\pm0.01$ \\
E1 (WISE) & 2022.33--2022.89 & 8 & 0.42--0.84 & \nodata & 1.07 & $1.01\pm0.10$ & 169 & $0.87\pm0.09$ \\
E2 (WISE) & 2023.25--2025.54 & 28 & 0.50--2.06 & \nodata & 0.86 & $0.81\pm0.03$ & 184 & $0.71\pm0.02$ \\
E3 (WISE) & 2025.22--2026.51 & 14 & 0.50--0.69 & \nodata & 0.17 & $0.15\pm0.02$ & 150 & $0.14\pm0.02$ \\
W (WISE) & 2026.05--2026.51 & 6 & 3.46--3.85 & \nodata & 1.01 & $0.82\pm0.06$ & 204 & $0.82\pm0.07$ \\
\enddata
\tablecomments{Each row is a segment of the piecewise-linear $r(t)$ fitted to the maxima in $F(t,r)$. $N$ is the number of assigned maxima, $\mu_r$ the slope with its 16--84\% interval from bootstrap resampling of the maxima with fixed epochs of the speed changes (Appendix~\ref{app:boxes}), and $\beta_{\rm app}=1.228\,\mu_r$. $\mu_{\rm W}$ and $\Phi_{\rm W}$ (east of north) are the proper motion and its direction from straight-line fits to the right ascension and declination of the matched WISE positions in the same interval, and $\mu_{r,{\rm W}}$ is the slope of their radial distance (outward positive, also for the counterjet), with 1$\sigma$ errors. For F2, the WISE fit of the fast segment uses the positions of 2025.13--2025.71, because the WISE positions already move outward before the break in $F(t,r)$. For the counterjet, the WISE fits use the positions of its WISE track from 2025.0, and $\mu_{\rm W}$ is raised by a drift of $\approx0.15$\,mas to the north. E1, E2, E3 and the off-ridge pattern W are found only by WISE. For E1 and E2, the rows give the moving phases after their stationary phases (Appendix~\ref{app:wise}), with $\beta_{\rm app}$ from the fit of the stationary-then-moving model. For E3 and W, the fits use all their WISE positions, and $\beta_{\rm app}$ is from $\mu_{r,{\rm W}}$.}
\end{deluxetable*}

\section{Limits on speed, viewing angle and Doppler factor}\label{app:geom}
\setcounter{figure}{0}\renewcommand{\thefigure}{G\arabic{figure}}

\begin{figure}[!htbp]
\centering
\includegraphics[width=0.6\textwidth]{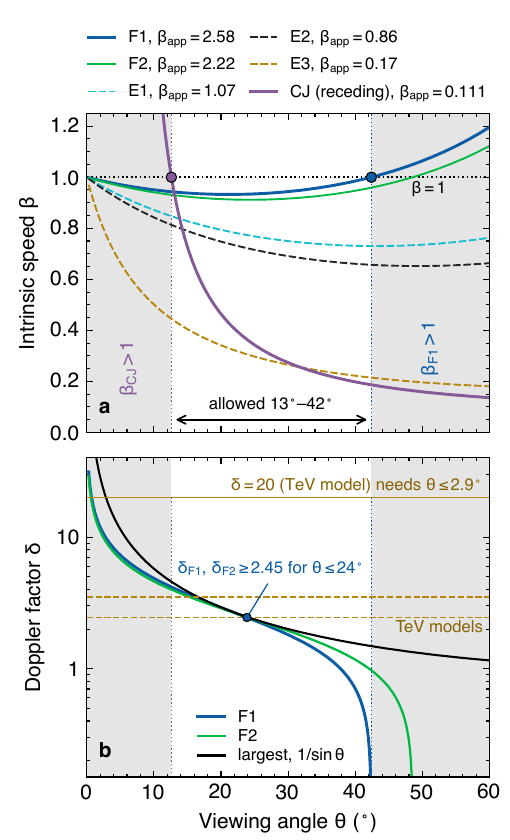}
\caption{Limits on the viewing angle and the Doppler factor from the measured apparent speeds. (a) Intrinsic speed $\beta$ against $\theta$. Each line gives the $\beta$ that a feature needs at each $\theta$ to produce its measured $\beta_{\rm app}$ (Equation~\ref{eq:betaapp}), for F1, F2, E1, E2 and E3 on the approaching side and for the receding counterjet. A limit forms where a line reaches $\beta=1$ (dots). Beyond $\theta=42^\circ$, F1 needs $\beta_{\rm F1}>1$, and below $\theta=13^\circ$ the counterjet needs $\beta_{\rm CJ}>1$, so that only $\theta=13^\circ$--$42^\circ$ is allowed for a bulk flow along one axis. (b) Doppler factor $\delta$ against $\theta$ for F1 and F2, and the largest $\delta$ at each $\theta$, $1/\sin\theta$. Dashed lines mark the $\delta=3.5$ of the TeV detections and the 2.45 of an intermediate state in 2022--2023 \citep{Godambe2024}, and the solid line $\delta=20$ \citep{Cao2025}. The dot marks where F1 and F2 fall below $\delta=2.45$, at $\theta=24^\circ$.}\label{fig:geom}
\end{figure}

For completeness, we review here how the limits of Section~\ref{sec:kin} follow from Equation~(\ref{eq:betaapp}). At a fixed $\theta$, the apparent speed increases monotonically with $\beta$, because $\partial\beta_{\rm app}/\partial\beta=\sin\theta/(1\mp\beta\cos\theta)^2>0$. Solving Equation~(\ref{eq:betaapp}) for $\beta$ therefore gives one intrinsic speed at each viewing angle,
\begin{equation}
\beta(\theta)=\frac{\beta_{\rm app}}{\sin\theta\pm\beta_{\rm app}\cos\theta},
\label{eq:betatheta}
\end{equation}
where the upper (lower) sign is for the approaching jet (receding counterjet). Figure~\ref{fig:geom}a shows Equation~(\ref{eq:betatheta}) for F1, F2, E1, E2, E3 and the counterjet.
Because $\beta_{\rm app}$ increases with $\beta$, the largest apparent speed at a given $\theta$ is reached for $\beta\rightarrow1$. With the half-angle identities $\sin\theta=2\sin(\theta/2)\cos(\theta/2)$, $1-\cos\theta=2\sin^2(\theta/2)$ and $1+\cos\theta=2\cos^2(\theta/2)$, Equation~(\ref{eq:betaapp}) gives in this limit
\begin{equation}
\beta_{\rm app}<\frac{\sin\theta}{1-\cos\theta}=\cot\frac{\theta}{2}\ \ \text{(approaching)},\qquad
\beta_{\rm app}<\frac{\sin\theta}{1+\cos\theta}=\tan\frac{\theta}{2}\ \ \text{(receding)}.
\label{eq:limits}
\end{equation}
A measured $\beta_{\rm app}$ therefore requires $\theta<2\arctan(1/\beta_{\rm app})$ on the approaching side, the $\theta_{\max}$ of \citet{Cohen2007}, and $\theta>2\arctan\beta_{\rm app}$ on the receding side. For F1 ($\beta_{\rm app}=2.58$) and the counterjet ($\beta_{\rm app}=0.111$), these give $\theta<42^\circ$ and $\theta>12.6^\circ$ (dots in Figure~\ref{fig:geom}a).
On the approaching side, $\beta(\theta)$ of Equation~(\ref{eq:betatheta}) is smallest where its denominator, $\sin\theta+\beta_{\rm app}\cos\theta$, is largest. Its derivative, $\cos\theta-\beta_{\rm app}\sin\theta$, vanishes at $\tan\theta=1/\beta_{\rm app}$, where the denominator equals $(1+\beta_{\rm app}^2)^{1/2}$. This gives $\beta\geq\beta_{\rm app}/(1+\beta_{\rm app}^2)^{1/2}$ and $\Gamma\geq(1+\beta_{\rm app}^2)^{1/2}$, or $\beta_{\rm app}\leq\beta\Gamma$ \citep{VermeulenCohen1994,Cohen2007}. For F1, $\Gamma\geq2.8$ at $\theta=21^\circ$.
To obtain $\delta$ for a measured $\beta_{\rm app}$, we write $D=\sin\theta+\beta_{\rm app}\cos\theta$. Equation~(\ref{eq:betatheta}) gives $\beta=\beta_{\rm app}/D$, $1-\beta\cos\theta=\sin\theta/D$ and $\Gamma^{-1}=(D^2-\beta_{\rm app}^2)^{1/2}/D$. The Doppler factor of Equation~(\ref{eq:betaapp}) is then
\begin{equation}
\delta(\theta)=\frac{(D^2-\beta_{\rm app}^2)^{1/2}}{\sin\theta}=\left(1+2\beta_{\rm app}\cot\theta-\beta_{\rm app}^2\right)^{1/2},
\label{eq:deltatheta}
\end{equation}
which is the relation $\tan\theta=2\beta_{\rm app}/(\beta_{\rm app}^2+\delta^2-1)$ of \citet{Hovatta2009} solved for $\delta$. This $\delta$ decreases monotonically with $\theta$, equals $(1+\beta_{\rm app}^2)^{1/2}$ at $\tan\theta=1/\beta_{\rm app}$ and goes to zero at $\theta=2\arctan(1/\beta_{\rm app})$ (F1 and F2 in Figure~\ref{fig:geom}b).
For a fixed $\theta$ and any $\beta$, setting ${\rm d}\delta/{\rm d}\beta=0$ in Equation~(\ref{eq:betaapp}) gives $\beta=\cos\theta$, that is $\sin\theta=1/\Gamma$, where $\delta=\Gamma$ \citep[cf.][]{Cohen2007}. The largest Doppler factor at a given $\theta$ is therefore
\begin{equation}
\delta_{\max}=\frac{1}{\sin\theta}.
\label{eq:deltamax}
\end{equation}
The F1 line touches this limit at $\theta=21^\circ$, where $\delta=\Gamma=2.8$. With $\theta\geq12.6^\circ$ from the counterjet, Equation~(\ref{eq:deltamax}) gives $\delta\leq4.6$ for any flow along the counterjet axis, if the counterjet motion is a bulk flow. Figure~\ref{fig:geom}b also compares $\delta$ with the values in models of the recent TeV flares of 3C\,84.

\clearpage
\section{Chance coincidence of the kinematic events and the GeV flares}\label{app:chance}
\setcounter{figure}{0}\renewcommand{\thefigure}{H\arabic{figure}}
\setcounter{table}{0}\renewcommand{\thetable}{H\arabic{table}}

\begin{figure}[!htbp]
\centering
\includegraphics[width=0.94\textwidth]{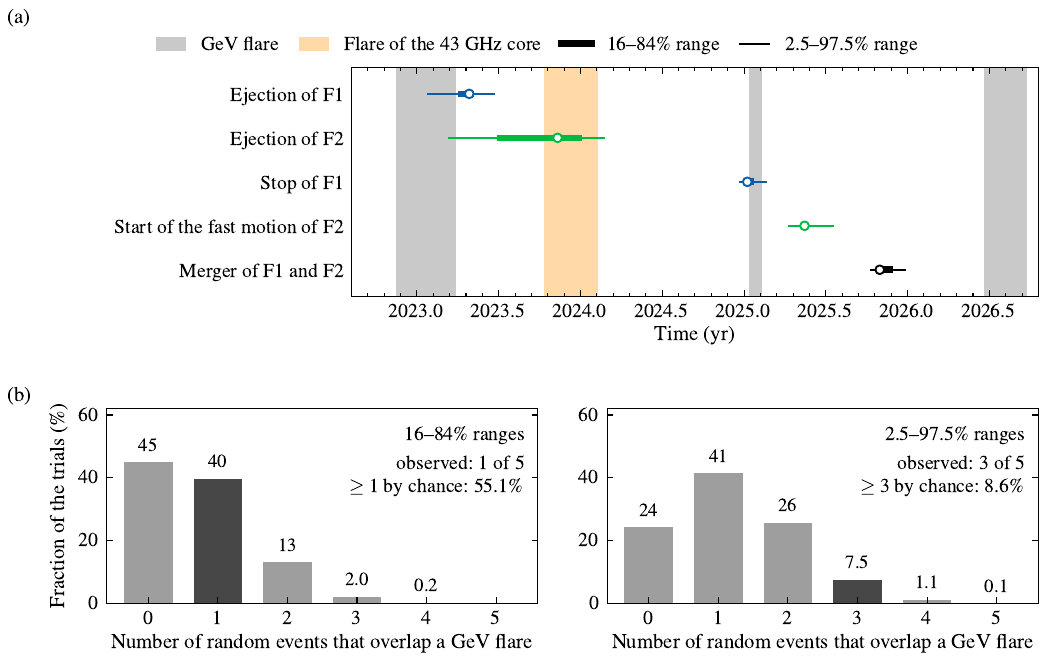}
\caption{Chance coincidence of the kinematic events of F1 and F2 with the GeV flares. Panel (a) shows the epochs of the five events (open circles) with their 16--84\% ranges (thick bars) and 2.5--97.5\% ranges (thin bars), in blue for F1, in green for F2 and in black for the merger. The gray bands are the GeV flares, and the orange band is the flare of the 43\,GHz core in 2023.78--2024.11. Panel (b) shows the distribution of the number of events that overlap a GeV flare when each event is given a random epoch, for the 16--84\% ranges (left) and for the 2.5--97.5\% ranges (right). The dark bar is the observed number, and the numbers above the bars are the fractions of the $10^6$ trials in percent.}\label{fig:chance}
\end{figure}

The five kinematic events of F1 and F2 are the ejections of F1 and F2 (for which we used the $F(t,r)$ fit among the three estimates of Figure~\ref{fig:timing}b), the stop of F1, the start of the fast motion of F2 and the merger (Section~\ref{sec:timing}, Figure~\ref{fig:chance}a). The three GeV flares cover 0.58\,yr of the 6.6\,yr of our data. An event overlaps a flare when the 16--84\% range of its epoch, or its 2.5--97.5\% range, overlaps the flare. Both ranges are percentiles of the bootstrap distribution of the epoch ($10^4$ resamplings for the wider range). With the 16--84\% ranges, only the stop of F1 overlaps a GeV flare. With the 2.5--97.5\% ranges, the two ejections and the stop of F1 overlap a flare, although the range of the ejection of F2 (2023.19--2024.15) reaches the 2022--2023 flare by only 0.05\,yr. The start of the fast motion of F2 and the merger overlap no flare.

We tested the statistical significance of these overlaps with random epochs, in a similar way as \citet{Jorstad2001}. We kept the flares at their observed times, gave each event a random epoch in 2020.0--2026.6 with its observed range, and counted the overlaps in $10^6$ trials (Figure~\ref{fig:chance}b). With the 16--84\% ranges, at least one of the five random events overlaps a flare in 55\% of the trials. With the 2.5--97.5\% ranges, three or more do so in 8.6\% of the trials. Therefore, the observed overlaps can arise by chance. The least likely one is that of the stop of F1, which a random epoch reproduces in 11\% of the trials, and this is not significant either. When the flare of the 43\,GHz core in 2023.78--2024.11 is added to the GeV flares, two and three events overlap a flare in the data, and random epochs result in at least as many in 30\% and 21\% of the trials, respectively. The test treats the five epochs as independent, and we selected the events after the comparison with the flares, so that these probabilities are only indicative.

\clearpage\onecolumngrid
\bibliographystyle{aasjournal}
\bibliography{references}

@ARTICLE{IceCube2026b,
       author = {{Mand}, Alicia and {Vandenbroucke}, Justin},
        title = "{NGC 1275: Upper limits from a neutrino search with IceCube}",
      journal = {The Astronomer's Telegram},
         year = 2026,
        month = sep,
       volume = {18079},
        pages = {1},
       adsurl = {https://ui.adsabs.harvard.edu/abs/2026ATel18079....1M}
}

@ARTICLE{Khurana2026,
       author = {{Khurana}, Mani and {Dar}, Zahoor Ahmed},
        title = "{MACE detection of a strong VHE gamma-ray flare from NGC 1275}",
      journal = {The Astronomer's Telegram},
         year = 2026,
        month = sep,
       volume = {18064},
        pages = {1},
       adsurl = {https://ui.adsabs.harvard.edu/abs/2026ATel18064....1K}
}

@ARTICLE{Paneque2026,
       author = {{Paneque}, David and {Rosillo}, Mireia Nievas and {Caroff}, Sami and {Pecimotika}, Mario and {Arbet-Engels}, Axel and {Santos}, Jorge Otero},
        title = "{Detection of an exceptionally bright VHE gamma-ray flare from the radiogalaxy NGC 1275 with MAGIC and LST-1}",
      journal = {The Astronomer's Telegram},
         year = 2026,
        month = sep,
       volume = {18060},
        pages = {1},
       adsurl = {https://ui.adsabs.harvard.edu/abs/2026ATel18060....1P}
}

@ARTICLE{Wang2026,
       author = {{Wang}, Zhen-Jie and {Tan}, Hong-Bin and {Liu}, Ruo-Yu},
        title = "{Model for magnetic reconnection as the origin of TeV outbursts from NGC 1275}",
      journal = {\prd},
         year = 2026,
        month = aug,
       volume = {114},
       number = {4},
          eid = {043003},
        pages = {043003},
          doi = {10.1103/9hwf-19vf},
       adsurl = {https://ui.adsabs.harvard.edu/abs/2026PhRvD.114d3003W}
}

@ARTICLE{IceCube2026a,
       author = {{Hori}, Sam and {Vandenbroucke}, Justin},
        title = "{NGC 1275: Upper limits from a neutrino search with IceCube}",
      journal = {The Astronomer's Telegram},
         year = 2026,
        month = aug,
       volume = {18018},
        pages = {1},
       adsurl = {https://ui.adsabs.harvard.edu/abs/2026ATel18018....1H}
}

@ARTICLE{Xiang2026,
       author = {{Xiang}, Guangman and {Hu}, Shicong and {Zha}, Min and {Yao}, Zhiguo and {Zhou}, Jianeng and {Xing}, Yi},
        title = "{LHAASO-WCDA Detection of Strong TeV Flaring Activity from the Radio Galaxy NGC 1275}",
      journal = {The Astronomer's Telegram},
         year = 2026,
        month = aug,
       volume = {17957},
        pages = {1},
       adsurl = {https://ui.adsabs.harvard.edu/abs/2026ATel17957....1X}
}

@ARTICLE{vanZyl2026,
       author = {{van Zyl}, Pfesi and {Monti-Guarnieri}, Pietro},
        title = "{Fermi-LAT detection of renewed gamma-ray activity from the radio galaxy NGC 1275}",
      journal = {The Astronomer's Telegram},
         year = 2026,
        month = aug,
       volume = {17937},
        pages = {1},
       adsurl = {https://ui.adsabs.harvard.edu/abs/2026ATel17937....1V}
}

@ARTICLE{Kovalev2026,
       author = {{Kovalev}, Y.~Y. and {Eppel}, F. and {Homan}, D.~C. and {Plavin}, A.~V. and {Benke}, P. and {Erkenov}, A.~K. and {Gomez}, J.~L. and {Kadler}, M. and {Kellermann}, K.~I. and {Kivokurtseva}, P.~I. and {Kovalev}, Yu. A. and {Lister}, M.~L. and {Makeev}, V.~A. and {Popkov}, A.~V. and {Pushkarev}, A.~B. and {Ros}, E. and {Savolainen}, T. and {Sotnikova}, Yu. V. and {Troitsky}, S.~V.},
        title = "{A hidden ultra-relativistic spine in the jet of a neutrino-associated blazar}",
      journal = {arXiv e-prints},
         year = 2026,
        month = jun,
          eid = {arXiv:2606.27430},
        pages = {arXiv:2606.27430},
          doi = {10.48550/arXiv.2606.27430},
archivePrefix = {arXiv},
       eprint = {2606.27430},
 primaryClass = {astro-ph.HE},
       adsurl = {https://ui.adsabs.harvard.edu/abs/2026arXiv260627430K}
}

@ARTICLE{Debbrecht2026,
       author = {{Debbrecht}, L.~C. and {Paraschos}, G.~F. and {Ros}, E. and {Krichbaum}, T.~P. and {Bach}, U. and {Gurwell}, M.~A. and {Hodgson}, J.~A. and {Janssen}, M. and {Kim}, J.-Y. and {Lisakov}, M.~M. and {MacDonald}, N.~R. and {Nair}, D.~G. and {Oh}, J. and {Zensus}, J.~A.},
        title = "{Spectral index evolution of the limb-brightened jet in 3C 84}",
      journal = {\aap},
         year = 2026,
        month = may,
       volume = {709},
          eid = {A192},
        pages = {A192},
          doi = {10.1051/0004-6361/202558540},
archivePrefix = {arXiv},
       eprint = {2604.11875},
 primaryClass = {astro-ph.HE},
       adsurl = {https://ui.adsabs.harvard.edu/abs/2026A&A...709A.192D}
}

@ARTICLE{Paraschos2026,
       author = {{Paraschos}, Georgios F. and {Liodakis}, Ioannis and {Jorstad}, Svetlana and {Kovalev}, Yuri Y. and {Chakraborty}, Sudip and {Marin}, Fr{\'e}d{\'e}ric and {Ehlert}, Steven R. and {Traianou}, Efthalia and {Debbrecht}, Lena C. and {Agudo}, Iv{\'a}n and {Barnouin}, Thibault and {Casey}, Jacob J. and {Di Gesu}, Laura and {Kaaret}, Philip and {Kim}, Dawoon E. and {Kislat}, Fabian and {Ratheesh}, Ajay and {Saade}, M. Lynne and {Tombesi}, Francesco and {Marscher}, Alan and {G{\'o}mez}, Jos{\'e}-Luis and {Pushkarev}, Alexander B. and {Savolainen}, Tuomas and {Myserlis}, Ioannis and {Gurwell}, Mark and {Keating}, Garrett and {Rao}, Ramprasad and {Kang}, Sincheol and {Lee}, Sang-Sung and {Kim}, Sanghyun and {Yeon Cheong}, Whee and {Jeong}, Hyeon-Woo and {Song}, Chanwoo and {Li}, Shan and {Nam}, Myeong-Seok and {{\'A}lvarez-Ortega}, Diego and {Casadio}, Carolina and {Chen}, Chien-Ting and {Costa}, Enrico and {Churazov}, Eugene and {Ferrazzoli}, Riccardo and {Galanti}, Giorgio and {Khabibullin}, Ildar and {O'Dell}, Stephen L. and {Pacciani}, Luigi and {Roncadelli}, Marco and {Roberts}, Oliver J. and {Soffitta}, Paolo and {Swartz}, Douglas A. and {Tavecchio}, Fabrizio and {Weisskopf}, Martin C. and {Zhuravleva}, Irina},
        title = "{Where within the 3C 84 jet are {\ensuremath{\gamma}}-rays produced?}",
      journal = {\aap},
         year = 2026,
        month = may,
       volume = {709},
          eid = {A92},
        pages = {A92},
          doi = {10.1051/0004-6361/202659250},
archivePrefix = {arXiv},
       eprint = {2603.22403},
 primaryClass = {astro-ph.HE},
       adsurl = {https://ui.adsabs.harvard.edu/abs/2026A&A...709A..92P}
}

@ARTICLE{Cao2025,
       author = {{Cao}, Zhen and {Aharonian}, F. and {Axikegu} and {Bai}, Y.~X. and {Bao}, Y.~W. and {Bastieri}, D. and {Bi}, X.~J. and {Bi}, Y.~J. and {Bian}, W. and {Bukevich}, A.~V. and {Cao}, Q. and {Cao}, W.~Y. and {Cao}, Z. and {Chang}, J. and {Chang}, J.~F. and {Chen}, A.~M. and {Chen}, E.~S. and {Chen}, H.~X. and {Chen}, L. and {Chen}, M.~J. and {Chen}, M.~L. and {Chen}, Q.~H. and {Chen}, S. and {Chen}, S.~H. and {Chen}, S.~Z. and {Chen}, T.~L. and {Chen}, Y. and {Cheng}, N. and {Cheng}, Y.~D. and {Chu}, M.~C. and {Cui}, M.~Y. and {Cui}, S.~W. and {Cui}, X.~H. and {Cui}, Y.~D. and {Dai}, B.~Z. and {Dai}, H.~L. and {Dai}, Z.~G. and {Danzengluobu} and {Dong}, X.~Q. and {Duan}, K.~K. and {Fan}, J.~H. and {Fan}, Y.~Z. and {Fang}, J. and {Fang}, J.~H. and {Fang}, K. and {Feng}, C.~F. and {Feng}, H. and {Feng}, L. and {Feng}, S.~H. and {Feng}, X.~T. and {Feng}, Y. and {Feng}, Y.~L. and {Gabici}, S. and {Gao}, B. and {Gao}, C.~D. and {Gao}, Q. and {Gao}, W. and {Gao}, W.~K. and {Ge}, M.~M. and {Ge}, T.~T. and {Geng}, L.~S. and {Giacinti}, G. and {Gong}, G.~H. and {Gou}, Q.~B. and {Gu}, M.~H. and {Guo}, F.~L. and {Guo}, J. and {Guo}, X.~L. and {Guo}, Y.~Q. and {Guo}, Y.~Y. and {Han}, Y.~A. and {Hannuksela}, O.~A. and {Hasan}, M. and {He}, H.~H. and {He}, H.~N. and {He}, J.~Y. and {He}, Y. and {Hor}, Y.~K. and {Hou}, B.~W. and {Hou}, C. and {Hu}, H.~B. and {Hu}, Q. and {Hu}, S.~C. and {Huang}, C. and {Huang}, D.~H. and {Huang}, T.~Q. and {Huang}, W.~J. and {Huang}, X.~T. and {Huang}, X.~Y. and {Huang}, Y. and {Huang}, Y.~Y. and {Ji}, X.~L. and {Jia}, H.~Y. and {Jia}, K. and {Jiang}, H.~B. and {Jiang}, K. and {Jiang}, X.~W. and {Jiang}, Z.~J. and {Jin}, M. and {Kang}, M.~M. and {Karpikov}, I. and {Khangulyan}, D. and {Kuleshov}, D. and {Kurinov}, K. and {Li}, B.~B. and {Li}, C.~M. and {Li}, C. and {Li}, D. and {Li}, F. and {Li}, H.~B. and {Li}, H.~C. and {Li}, J. and {Li}, K. and {Li}, S.~D. and {Li}, W.~L. and {Li}, X.~R. and {Li}, X. and {Li}, Y.~Z. and {Li}, Z. and {Liang}, E.~W. and {Liang}, Y.~F. and {Lin}, S.~J. and {Liu}, B. and {Liu}, C. and {Liu}, D. and {Liu}, D.~B. and {Liu}, H. and {Liu}, H.~D. and {Liu}, J. and {Liu}, J.~L. and {Liu}, M.~Y. and {Liu}, R.~Y. and {Liu}, S.~M. and {Liu}, W. and {Liu}, Y. and {Liu}, Y.~N. and {Luo}, Q. and {Luo}, Y. and {Lv}, H.~K. and {Ma}, B.~Q. and {Ma}, L.~L. and {Ma}, X.~H. and {Mao}, J.~R. and {Min}, Z. and {Mitthumsiri}, W. and {Mu}, H.~J. and {Nan}, Y.~C. and {Neronov}, A. and {Ng}, K.~C.~Y. and {Ou}, L.~J. and {Pattarakijwanich}, P. and {Pei}, Z.~Y. and {Qi}, J.~C. and {Qi}, M.~Y. and {Qiao}, B.~Q. and {Qin}, J.~J. and {Raza}, A. and {Ruffolo}, D. and {S{\'a}iz}, A. and {Saeed}, M. and {Semikoz}, D. and {Shao}, L. and {Shchegolev}, O. and {Sheng}, X.~D. and {Shu}, F.~W. and {Song}, H.~C. and {Stenkin}, Yu V. and {Stepanov}, V. and {Su}, Y. and {Sun}, D.~X. and {Sun}, Q.~N. and {Sun}, X.~N. and {Sun}, Z.~B. and {Takata}, J. and {Tam}, P.~H.~T. and {Tang}, Q.~W. and {Tang}, R. and {Tang}, Z.~B. and {Tian}, W.~W. and {Wan}, L.~H. and {Wang}, C. and {Wang}, C.~B. and {Wang}, G.~W. and {Wang}, H.~G. and {Wang}, H.~H. and {Wang}, J.~C. and {Wang}, K. and {Wang}, L.~P. and {Wang}, L.~Y. and {Wang}, P.~H. and {Wang}, R. and {Wang}, W. and {Wang}, X.~G. and {Wang}, X.~Y. and {Wang}, Y. and {Wang}, Y.~D. and {Wang}, Y.~J. and {Wang}, Z.~H. and {Wang}, Z.~X. and {Wang}, Z.},
        title = "{Detection of two TeV gamma-ray outbursts from NGC 1275 by LHAASO}",
      journal = {\mnras},
         year = 2025,
        month = jun,
       volume = {540},
       number = {2},
        pages = {1860-1869},
          doi = {10.1093/mnras/stae2512},
archivePrefix = {arXiv},
       eprint = {2411.01215},
 primaryClass = {astro-ph.HE},
       adsurl = {https://ui.adsabs.harvard.edu/abs/2025MNRAS.540.1860C}
}

@ARTICLE{Foschi2025,
       author = {{Foschi}, M. and {G{\'o}mez}, J.~L. and {Fuentes}, A. and {Cho}, I. and {Marscher}, A.~P. and {Jorstad}, S.},
        title = "{Evolution, speed, and precession of the parsec-scale jet in the 3C 84 radio galaxy: Super-resolved images from multi-epoch observations at 43 GHz by the Very Long Baseline Array}",
      journal = {\aap},
         year = 2025,
        month = apr,
       volume = {696},
          eid = {A17},
        pages = {A17},
          doi = {10.1051/0004-6361/202453406},
archivePrefix = {arXiv},
       eprint = {2412.09215},
 primaryClass = {astro-ph.HE},
       adsurl = {https://ui.adsabs.harvard.edu/abs/2025A&A...696A..17F}
}

@ARTICLE{Godambe2024,
       author = {{Godambe}, S. and {Mankuzhiyil}, N. and {Borwankar}, C. and {Ghosal}, B. and {Tolamatti}, A. and {Pal}, M. and {Chandra}, P. and {Khurana}, M. and {Pandey}, P. and {Dar}, Z.~A. and {Godiyal}, S. and {Hariharan}, J. and {Anand}, Keshav and {Norlha}, S. and {Sarkar}, D. and {Thubstan}, R. and {Venugopal}, K. and {Pathania}, A. and {Kotwal}, S. and {Kumar}, Raj and {Bhatt}, N. and {Chanchalani}, K. and {Das}, M. and {Singh}, K.~K. and {Gour}, K.~K. and {Kothari}, M. and {Kumar}, Nandan and {Kumar}, Naveen and {Marandi}, P. and {Kushwaha}, C.~P. and {Koul}, M.~K. and {Dorjey}, P. and {Dorji}, N. and {Chitnis}, V.~R. and {Rannot}, R.~C. and {Bhattacharyya}, S. and {Chouhan}, N. and {Dhar}, V.~K. and {Sharma}, M. and {Yadav}, K.~K.},
        title = "{Very High-energy Gamma-Ray Episodic Activity of Radio Galaxy NGC 1275 in 2022─2023 Measured with MACE}",
      journal = {\apjl},
         year = 2024,
        month = oct,
       volume = {974},
       number = {2},
          eid = {L31},
        pages = {L31},
          doi = {10.3847/2041-8213/ad8083},
archivePrefix = {arXiv},
       eprint = {2411.01823},
 primaryClass = {astro-ph.HE},
       adsurl = {https://ui.adsabs.harvard.edu/abs/2024ApJ...974L..31G}
}

@ARTICLE{Kam2024,
       author = {{Kam}, Minchul and {Hodgson}, Jeffrey A. and {Park}, Jongho and {Kino}, Motoki and {Nagai}, Hiroshi and {Trippe}, Sascha and {Wagner}, Alexander Y.},
        title = "{Evolution of the Termination Region of the Parsec-scale Jet of 3C 84 Over the Past 20 yr}",
      journal = {\apj},
         year = 2024,
        month = aug,
       volume = {970},
       number = {2},
          eid = {176},
        pages = {176},
          doi = {10.3847/1538-4357/ad51dc},
archivePrefix = {arXiv},
       eprint = {2312.13666},
 primaryClass = {astro-ph.HE},
       adsurl = {https://ui.adsabs.harvard.edu/abs/2024ApJ...970..176K}
}

@ARTICLE{Park2024,
       author = {{Park}, Jongho and {Kino}, Motoki and {Nagai}, Hiroshi and {Nakamura}, Masanori and {Asada}, Keiichi and {Kam}, Minchul and {Hodgson}, Jeffrey A.},
        title = "{Observational evidence to support a dense ambient medium shaping the jet in 3C 84}",
      journal = {\aap},
         year = 2024,
        month = may,
       volume = {685},
          eid = {A115},
        pages = {A115},
          doi = {10.1051/0004-6361/202347562},
archivePrefix = {arXiv},
       eprint = {2311.08647},
 primaryClass = {astro-ph.HE},
       adsurl = {https://ui.adsabs.harvard.edu/abs/2024A&A...685A.115P}
}

@ARTICLE{Abdollahi2023,
       author = {{Abdollahi}, S. and {Ajello}, M. and {Baldini}, L. and {Ballet}, J. and {Bastieri}, D. and {Becerra Gonzalez}, J. and {Bellazzini}, R. and {Berretta}, A. and {Bissaldi}, E. and {Bonino}, R. and {Brill}, A. and {Bruel}, P. and {Burns}, E. and {Buson}, S. and {Cameron}, R.~A. and {Caputo}, R. and {Caraveo}, P.~A. and {Cibrario}, N. and {Ciprini}, S. and {Cristarella Orestano}, P. and {Crnogorcevic}, M. and {Cutini}, S. and {D'Ammando}, F. and {De Gaetano}, S. and {Digel}, S.~W. and {Di Lalla}, N. and {Di Venere}, L. and {Dom{\'\i}nguez}, A. and {Ramazani}, V. Fallah and {Fegan}, S.~J. and {Ferrara}, E.~C. and {Fiori}, A. and {Fleischhack}, H. and {Franckowiak}, A. and {Fukazawa}, Y. and {Fusco}, P. and {Gammaldi}, V. and {Gargano}, F. and {Garrappa}, S. and {Gasbarra}, C. and {Gasparrini}, D. and {Giglietto}, N. and {Giordano}, F. and {Giroletti}, M. and {Green}, D. and {Grenier}, I.~A. and {Guiriec}, S. and {Gustafsson}, M. and {Hays}, E. and {Horan}, D. and {Hou}, X. and {J{\'o}hannesson}, G. and {Kerr}, M. and {Kocevski}, D. and {Kuss}, M. and {Latronico}, L. and {Li}, J. and {Liodakis}, I. and {Longo}, F. and {Loparco}, F. and {Lorusso}, L. and {Lott}, B. and {Lovellette}, M.~N. and {Lubrano}, P. and {Maldera}, S. and {Manfreda}, A. and {Mart{\'\i}-Devesa}, G. and {Mazziotta}, M.~N. and {Mereu}, I. and {Meyer}, M. and {Michelson}, P.~F. and {Mizuno}, T. and {Monzani}, M.~E. and {Morselli}, A. and {Moskalenko}, I.~V. and {Negro}, M. and {Omodei}, N. and {Orlando}, E. and {Ormes}, J.~F. and {Paneque}, D. and {Panzarini}, G. and {Perkins}, J.~S. and {Persic}, M. and {Pesce-Rollins}, M. and {Pillera}, R. and {Porter}, T.~A. and {Principe}, G. and {Racusin}, J.~L. and {Rain{\`o}}, S. and {Rando}, R. and {Rani}, B. and {Razzano}, M. and {Razzaque}, S. and {Reimer}, A. and {Reimer}, O. and {S{\'a}nchez-Conde}, M. and {Parkinson}, P.~M. Saz and {Scargle}, Jeff and {Scotton}, L. and {Serini}, D. and {Sgr{\`o}}, C. and {Siskind}, E.~J. and {Spandre}, G. and {Spinelli}, P. and {Suson}, D.~J. and {Tajima}, H. and {Thompson}, D.~J. and {Torres}, D.~F. and {Valverde}, J. and {Venters}, T. and {Wadiasingh}, Z. and {Wagner}, S. and {Wood}, K.},
        title = "{The Fermi-LAT Lightcurve Repository}",
      journal = {\apjs},
         year = 2023,
        month = apr,
       volume = {265},
       number = {2},
          eid = {31},
        pages = {31},
          doi = {10.3847/1538-4365/acbb6a},
archivePrefix = {arXiv},
       eprint = {2301.01607},
 primaryClass = {astro-ph.HE},
       adsurl = {https://ui.adsabs.harvard.edu/abs/2023ApJS..265...31A}
}

@ARTICLE{Paraschos2023,
       author = {{Paraschos}, G.~F. and {Mpisketzis}, V. and {Kim}, J.-Y. and {Witzel}, G. and {Krichbaum}, T.~P. and {Zensus}, J.~A. and {Gurwell}, M.~A. and {L{\"a}hteenm{\"a}ki}, A. and {Tornikoski}, M. and {Kiehlmann}, S. and {Readhead}, A.~C.~S.},
        title = "{A multi-band study and exploration of the radio wave-{\ensuremath{\gamma}}-ray connection in 3C 84}",
      journal = {\aap},
         year = 2023,
        month = jan,
       volume = {669},
          eid = {A32},
        pages = {A32},
          doi = {10.1051/0004-6361/202244814},
archivePrefix = {arXiv},
       eprint = {2210.09795},
 primaryClass = {astro-ph.HE},
       adsurl = {https://ui.adsabs.harvard.edu/abs/2023A&A...669A..32P}
}

@ARTICLE{Blanch2022,
       author = {{Blanch}, Oscar and {Nievas Rosillo}, Mireia and {Arbet-Engels}, Axel and {Nigro}, Cosimo and {Molero}, Miguel},
        title = "{Detection of flaring very-high-energy gamma-ray emission from NGC 1275 with the MAGIC telescopes}",
      journal = {The Astronomer's Telegram},
         year = 2022,
        month = dec,
       volume = {15820},
        pages = {1},
       adsurl = {https://ui.adsabs.harvard.edu/abs/2022ATel15820....1B}
}

@ARTICLE{Paraschos2022,
       author = {{Paraschos}, G.~F. and {Krichbaum}, T.~P. and {Kim}, J.-Y. and {Hodgson}, J.~A. and {Oh}, J. and {Ros}, E. and {Zensus}, J.~A. and {Marscher}, A.~P. and {Jorstad}, S.~G. and {Gurwell}, M.~A. and {L{\"a}hteenm{\"a}ki}, A. and {Tornikoski}, M. and {Kiehlmann}, S. and {Readhead}, A.~C.~S.},
        title = "{Jet kinematics in the transversely stratified jet of 3C 84. A two-decade overview}",
      journal = {\aap},
         year = 2022,
        month = sep,
       volume = {665},
          eid = {A1},
        pages = {A1},
          doi = {10.1051/0004-6361/202243343},
archivePrefix = {arXiv},
       eprint = {2205.10281},
 primaryClass = {astro-ph.HE},
       adsurl = {https://ui.adsabs.harvard.edu/abs/2022A&A...665A...1P}
}

@ARTICLE{Weaver2022,
       author = {{Weaver}, Zachary R. and {Jorstad}, Svetlana G. and {Marscher}, Alan P. and {Morozova}, Daria A. and {Troitsky}, Ivan S. and {Agudo}, Iv{\'a}n and {G{\'o}mez}, Jos{\'e} L. and {L{\"a}hteenm{\"a}ki}, Anne and {Tammi}, Joni and {Tornikoski}, Merja},
        title = "{Kinematics of Parsec-scale Jets of Gamma-Ray Blazars at 43 GHz during 10 yr of the VLBA-BU-BLAZAR Program}",
      journal = {\apjs},
         year = 2022,
        month = may,
       volume = {260},
       number = {1},
          eid = {12},
        pages = {12},
          doi = {10.3847/1538-4365/ac589c},
archivePrefix = {arXiv},
       eprint = {2202.12290},
 primaryClass = {astro-ph.HE},
       adsurl = {https://ui.adsabs.harvard.edu/abs/2022ApJS..260...12W}
}

@ARTICLE{Oh2022,
       author = {{Oh}, Junghwan and {Hodgson}, Jeffrey A. and {Trippe}, Sascha and {Krichbaum}, Thomas P. and {Kam}, Minchul and {Paraschos}, Georgios Filippos and {Kim}, Jae-Young and {Rani}, Bindu and {Sohn}, Bong Won and {Lee}, Sang-Sung and {Lico}, Rocco and {Liuzzo}, Elisabetta and {Bremer}, Michael and {Zensus}, Anton},
        title = "{A persistent double nuclear structure in 3C 84}",
      journal = {\mnras},
         year = 2022,
        month = jan,
       volume = {509},
       number = {1},
        pages = {1024-1035},
          doi = {10.1093/mnras/stab3056},
archivePrefix = {arXiv},
       eprint = {2110.09811},
 primaryClass = {astro-ph.GA},
       adsurl = {https://ui.adsabs.harvard.edu/abs/2022MNRAS.509.1024O}
}

@ARTICLE{Kino2021,
       author = {{Kino}, Motoki and {Niinuma}, Kotaro and {Kawakatu}, Nozomu and {Nagai}, Hiroshi and {Giovannini}, Gabriele and {Orienti}, Monica and {Wajima}, Kiyoaki and {D'Ammando}, Filippo and {Hada}, Kazuhiro and {Giroletti}, Marcello and {Gurwell}, Mark},
        title = "{Morphological Transition of the Compact Radio Lobe in 3C 84 via the Strong Jet-Cloud Collision}",
      journal = {\apjl},
         year = 2021,
        month = oct,
       volume = {920},
       number = {1},
          eid = {L24},
        pages = {L24},
          doi = {10.3847/2041-8213/ac24fa},
       adsurl = {https://ui.adsabs.harvard.edu/abs/2021ApJ...920L..24K}
}

@ARTICLE{Hodgson2021,
       author = {{Hodgson}, Jeffrey A. and {Rani}, Bindu and {Oh}, Junghwan and {Marscher}, Alan and {Jorstad}, Svetlana and {Mizuno}, Yosuke and {Park}, Jongho and {Lee}, S.~S. and {Trippe}, Sascha and {Mertens}, Florent},
        title = "{A Detailed Kinematic Study of 3C 84 and Its Connection to {\ensuremath{\gamma}}-Rays}",
      journal = {\apj},
         year = 2021,
        month = jun,
       volume = {914},
       number = {1},
          eid = {43},
        pages = {43},
          doi = {10.3847/1538-4357/abf6dd},
archivePrefix = {arXiv},
       eprint = {2104.03081},
 primaryClass = {astro-ph.HE},
       adsurl = {https://ui.adsabs.harvard.edu/abs/2021ApJ...914...43H}
}

@ARTICLE{Punsly2021,
       author = {{Punsly}, Brian and {Nagai}, Hiroshi and {Savolainen}, Tuomas and {Orienti}, Monica},
        title = "{Observing the Time Evolution of the Multicomponent Nucleus of 3C 84}",
      journal = {\apj},
         year = 2021,
        month = apr,
       volume = {911},
       number = {1},
          eid = {19},
        pages = {19},
          doi = {10.3847/1538-4357/abe69f},
archivePrefix = {arXiv},
       eprint = {2102.07272},
 primaryClass = {astro-ph.GA},
       adsurl = {https://ui.adsabs.harvard.edu/abs/2021ApJ...911...19P}
}

@ARTICLE{Planck2020,
       author = {{Planck Collaboration} and {Aghanim}, N. and {Akrami}, Y. and {Ashdown}, M. and {Aumont}, J. and {Baccigalupi}, C. and {Ballardini}, M. and {Banday}, A.~J. and {Barreiro}, R.~B. and {Bartolo}, N. and {Basak}, S. and {Battye}, R. and {Benabed}, K. and {Bernard}, J.-P. and {Bersanelli}, M. and {Bielewicz}, P. and {Bock}, J.~J. and {Bond}, J.~R. and {Borrill}, J. and {Bouchet}, F.~R. and {Boulanger}, F. and {Bucher}, M. and {Burigana}, C. and {Butler}, R.~C. and {Calabrese}, E. and {Cardoso}, J.-F. and {Carron}, J. and {Challinor}, A. and {Chiang}, H.~C. and {Chluba}, J. and {Colombo}, L.~P.~L. and {Combet}, C. and {Contreras}, D. and {Crill}, B.~P. and {Cuttaia}, F. and {de Bernardis}, P. and {de Zotti}, G. and {Delabrouille}, J. and {Delouis}, J.-M. and {Di Valentino}, E. and {Diego}, J.~M. and {Dor{\'e}}, O. and {Douspis}, M. and {Ducout}, A. and {Dupac}, X. and {Dusini}, S. and {Efstathiou}, G. and {Elsner}, F. and {En{\ss}lin}, T.~A. and {Eriksen}, H.~K. and {Fantaye}, Y. and {Farhang}, M. and {Fergusson}, J. and {Fernandez-Cobos}, R. and {Finelli}, F. and {Forastieri}, F. and {Frailis}, M. and {Fraisse}, A.~A. and {Franceschi}, E. and {Frolov}, A. and {Galeotta}, S. and {Galli}, S. and {Ganga}, K. and {G{\'e}nova-Santos}, R.~T. and {Gerbino}, M. and {Ghosh}, T. and {Gonz{\'a}lez-Nuevo}, J. and {G{\'o}rski}, K.~M. and {Gratton}, S. and {Gruppuso}, A. and {Gudmundsson}, J.~E. and {Hamann}, J. and {Handley}, W. and {Hansen}, F.~K. and {Herranz}, D. and {Hildebrandt}, S.~R. and {Hivon}, E. and {Huang}, Z. and {Jaffe}, A.~H. and {Jones}, W.~C. and {Karakci}, A. and {Keih{\"a}nen}, E. and {Keskitalo}, R. and {Kiiveri}, K. and {Kim}, J. and {Kisner}, T.~S. and {Knox}, L. and {Krachmalnicoff}, N. and {Kunz}, M. and {Kurki-Suonio}, H. and {Lagache}, G. and {Lamarre}, J.-M. and {Lasenby}, A. and {Lattanzi}, M. and {Lawrence}, C.~R. and {Le Jeune}, M. and {Lemos}, P. and {Lesgourgues}, J. and {Levrier}, F. and {Lewis}, A. and {Liguori}, M. and {Lilje}, P.~B. and {Lilley}, M. and {Lindholm}, V. and {L{\'o}pez-Caniego}, M. and {Lubin}, P.~M. and {Ma}, Y.-Z. and {Mac{\'\i}as-P{\'e}rez}, J.~F. and {Maggio}, G. and {Maino}, D. and {Mandolesi}, N. and {Mangilli}, A. and {Marcos-Caballero}, A. and {Maris}, M. and {Martin}, P.~G. and {Martinelli}, M. and {Mart{\'\i}nez-Gonz{\'a}lez}, E. and {Matarrese}, S. and {Mauri}, N. and {McEwen}, J.~D. and {Meinhold}, P.~R. and {Melchiorri}, A. and {Mennella}, A. and {Migliaccio}, M. and {Millea}, M. and {Mitra}, S. and {Miville-Desch{\^e}nes}, M.-A. and {Molinari}, D. and {Montier}, L. and {Morgante}, G. and {Moss}, A. and {Natoli}, P. and {N{\o}rgaard-Nielsen}, H.~U. and {Pagano}, L. and {Paoletti}, D. and {Partridge}, B. and {Patanchon}, G. and {Peiris}, H.~V. and {Perrotta}, F. and {Pettorino}, V. and {Piacentini}, F. and {Polastri}, L. and {Polenta}, G. and {Puget}, J.-L. and {Rachen}, J.~P. and {Reinecke}, M. and {Remazeilles}, M. and {Renzi}, A. and {Rocha}, G. and {Rosset}, C. and {Roudier}, G. and {Rubi{\~n}o-Mart{\'\i}n}, J.~A. and {Ruiz-Granados}, B. and {Salvati}, L. and {Sandri}, M. and {Savelainen}, M. and {Scott}, D. and {Shellard}, E.~P.~S. and {Sirignano}, C. and {Sirri}, G. and {Spencer}, L.~D. and {Sunyaev}, R. and {Suur-Uski}, A.-S. and {Tauber}, J.~A. and {Tavagnacco}, D. and {Tenti}, M. and {Toffolatti}, L. and {Tomasi}, M. and {Trombetti}, T. and {Valenziano}, L. and {Valiviita}, J. and {Van Tent}, B. and {Vibert}, L. and {Vielva}, P. and {Villa}, F. and {Vittorio}, N. and {Wandelt}, B.~D. and {Wehus}, I.~K. and {White}, M. and {White}, S.~D.~M. and {Zacchei}, A. and {Zonca}, A.},
        title = "{Planck 2018 results. VI. Cosmological parameters}",
      journal = {\aap},
         year = 2020,
        month = sep,
       volume = {641},
          eid = {A6},
        pages = {A6},
          doi = {10.1051/0004-6361/201833910},
archivePrefix = {arXiv},
       eprint = {1807.06209},
 primaryClass = {astro-ph.CO},
       adsurl = {https://ui.adsabs.harvard.edu/abs/2020A&A...641A...6P}
}

@ARTICLE{Kim2019,
       author = {{Kim}, J.-Y. and {Krichbaum}, T.~P. and {Marscher}, A.~P. and {Jorstad}, S.~G. and {Agudo}, I. and {Thum}, C. and {Hodgson}, J.~A. and {MacDonald}, N.~R. and {Ros}, E. and {Lu}, R.-S. and {Bremer}, M. and {de Vicente}, P. and {Lindqvist}, M. and {Trippe}, S. and {Zensus}, J.~A.},
        title = "{Spatially resolved origin of millimeter-wave linear polarization in the nuclear region of 3C 84}",
      journal = {\aap},
         year = 2019,
        month = feb,
       volume = {622},
          eid = {A196},
        pages = {A196},
          doi = {10.1051/0004-6361/201832920},
archivePrefix = {arXiv},
       eprint = {1811.07815},
 primaryClass = {astro-ph.GA},
       adsurl = {https://ui.adsabs.harvard.edu/abs/2019A&A...622A.196K}
}

@ARTICLE{Rieger2018,
       author = {{Rieger}, Frank M. and {Levinson}, Amir},
        title = "{Radio Galaxies at VHE Energies}",
      journal = {Galaxies},
         year = 2018,
        month = nov,
       volume = {6},
       number = {4},
          eid = {116},
        pages = {116},
          doi = {10.3390/galaxies6040116},
archivePrefix = {arXiv},
       eprint = {1810.05409},
 primaryClass = {astro-ph.HE},
       adsurl = {https://ui.adsabs.harvard.edu/abs/2018Galax...6..116R}
}

@ARTICLE{MAGIC2018,
       author = {{MAGIC Collaboration} and {Ansoldi}, S. and {Antonelli}, L.~A. and {Arcaro}, C. and {Baack}, D. and {Babi{\'c}}, A. and {Banerjee}, B. and {Bangale}, P. and {Barres de Almeida}, U. and {Barrio}, J.~A. and {Becerra Gonz{\'a}lez}, J. and {Bednarek}, W. and {Bernardini}, E. and {Berse}, R. Ch. and {Berti}, A. and {Bhattacharyya}, W. and {Bigongiari}, C. and {Biland}, A. and {Blanch}, O. and {Bonnoli}, G. and {Carosi}, R. and {Ceribella}, G. and {Chatterjee}, A. and {Colak}, S.~M. and {Colin}, P. and {Colombo}, E. and {Contreras}, J.~L. and {Cortina}, J. and {Covino}, S. and {Cumani}, P. and {D'Elia}, V. and {da Vela}, P. and {Dazzi}, F. and {de Angelis}, A. and {de Lotto}, B. and {Delfino}, M. and {Delgado}, J. and {di Pierro}, F. and {Dom{\'\i}nguez}, A. and {Dominis Prester}, D. and {Dorner}, D. and {Doro}, M. and {Einecke}, S. and {Elsaesser}, D. and {Fallah Ramazani}, V. and {Fattorini}, A. and {Fern{\'a}ndez-Barral}, A. and {Ferrara}, G. and {Fidalgo}, D. and {Foffano}, L. and {Fonseca}, M.~V. and {Font}, L. and {Fruck}, C. and {Galindo}, D. and {Gallozzi}, S. and {Garc{\'\i}a L{\'o}pez}, R.~J. and {Garczarczyk}, M. and {Gaug}, M. and {Giammaria}, P. and {Godinovi{\'c}}, N. and {Gora}, D. and {Guberman}, D. and {Hadasch}, D. and {Hahn}, A. and {Hassan}, T. and {Hayashida}, M. and {Herrera}, J. and {Hoang}, J. and {Hose}, J. and {Hrupec}, D. and {Ishio}, K. and {Konno}, Y. and {Kubo}, H. and {Kushida}, J. and {Lamastra}, A. and {Lelas}, D. and {Leone}, F. and {Lindfors}, E. and {Lombardi}, S. and {Longo}, F. and {L{\'o}pez}, M. and {Maggio}, C. and {Majumdar}, P. and {Makariev}, M. and {Maneva}, G. and {Manganaro}, M. and {Mannheim}, K. and {Maraschi}, L. and {Mariotti}, M. and {Mart{\'\i}nez}, M. and {Masuda}, S. and {Mazin}, D. and {Mielke}, K. and {Minev}, M. and {Miranda}, J.~M. and {Mirzoyan}, R. and {Moralejo}, A. and {Moreno}, V. and {Moretti}, E. and {Nagayoshi}, T. and {Neustroev}, V. and {Niedzwiecki}, A. and {Nievas Rosillo}, M. and {Nigro}, C. and {Nilsson}, K. and {Ninci}, D. and {Nishijima}, K. and {Noda}, K. and {Nogu{\'e}s}, L. and {Paiano}, S. and {Palacio}, J. and {Paneque}, D. and {Paoletti}, R. and {Paredes}, J.~M. and {Pedaletti}, G. and {Pe{\~n}il}, P. and {Peresano}, M. and {Persic}, M. and {Pfrang}, K. and {Prada Moroni}, P.~G. and {Prandini}, E. and {Puljak}, I. and {Garcia}, J.~R. and {Reichardt}, I. and {Rhode}, W. and {Rib{\'o}}, M. and {Rico}, J. and {Righi}, C. and {Rugliancich}, A. and {Saha}, L. and {Saito}, T. and {Satalecka}, K. and {Schweizer}, T. and {Sitarek}, J. and {{\v{S}}nidari{\'c}}, I. and {Sobczynska}, D. and {Stamerra}, A. and {Strzys}, M. and {Suri{\'c}}, T. and {Takahashi}, M. and {Tavecchio}, F. and {Temnikov}, P. and {Terzi{\'c}}, T. and {Teshima}, M. and {Torres-Alb{\`a}}, N. and {Tsujimoto}, S. and {Vanzo}, G. and {Vazquez Acosta}, M. and {Vovk}, I. and {Ward}, J.~E. and {Will}, M. and {Zari{\'c}}, D. and {Glawion}, D. and {Takalo}, L.~O. and {Jormanainen}, J.},
        title = "{Gamma-ray flaring activity of NGC1275 in 2016-2017 measured by MAGIC}",
      journal = {\aap},
         year = 2018,
        month = sep,
       volume = {617},
          eid = {A91},
        pages = {A91},
          doi = {10.1051/0004-6361/201832895},
archivePrefix = {arXiv},
       eprint = {1806.01559},
 primaryClass = {astro-ph.HE},
       adsurl = {https://ui.adsabs.harvard.edu/abs/2018A&A...617A..91M}
}

@ARTICLE{Lister2018,
       author = {{Lister}, M.~L. and {Aller}, M.~F. and {Aller}, H.~D. and {Hodge}, M.~A. and {Homan}, D.~C. and {Kovalev}, Y.~Y. and {Pushkarev}, A.~B. and {Savolainen}, T.},
        title = "{MOJAVE. XV. VLBA 15 GHz Total Intensity and Polarization Maps of 437 Parsec-scale AGN Jets from 1996 to 2017}",
      journal = {\apjs},
         year = 2018,
        month = jan,
       volume = {234},
       number = {1},
          eid = {12},
        pages = {12},
          doi = {10.3847/1538-4365/aa9c44},
archivePrefix = {arXiv},
       eprint = {1711.07802},
 primaryClass = {astro-ph.GA},
       adsurl = {https://ui.adsabs.harvard.edu/abs/2018ApJS..234...12L}
}

@ARTICLE{Jorstad2017,
       author = {{Jorstad}, Svetlana G. and {Marscher}, Alan P. and {Morozova}, Daria A. and {Troitsky}, Ivan S. and {Agudo}, Iv{\'a}n and {Casadio}, Carolina and {Foord}, Adi and {G{\'o}mez}, Jos{\'e} L. and {MacDonald}, Nicholas R. and {Molina}, Sol N. and {L{\"a}hteenm{\"a}ki}, Anne and {Tammi}, Joni and {Tornikoski}, Merja},
        title = "{Kinematics of Parsec-scale Jets of Gamma-Ray Blazars at 43 GHz within the VLBA-BU-BLAZAR Program}",
      journal = {\apj},
         year = 2017,
        month = sep,
       volume = {846},
       number = {2},
          eid = {98},
        pages = {98},
          doi = {10.3847/1538-4357/aa8407},
archivePrefix = {arXiv},
       eprint = {1711.03983},
 primaryClass = {astro-ph.GA},
       adsurl = {https://ui.adsabs.harvard.edu/abs/2017ApJ...846...98J}
}

@ARTICLE{Fujita2017,
       author = {{Fujita}, Yutaka and {Nagai}, Hiroshi},
        title = "{Discovery of a new subparsec counterjet in NGC 1275: the inclination angle and the environment}",
      journal = {\mnras},
         year = 2017,
        month = feb,
       volume = {465},
       number = {1},
        pages = {L94-L98},
          doi = {10.1093/mnrasl/slw217},
archivePrefix = {arXiv},
       eprint = {1609.04017},
 primaryClass = {astro-ph.HE},
       adsurl = {https://ui.adsabs.harvard.edu/abs/2017MNRAS.465L..94F}
}

@ARTICLE{Mertens2016,
       author = {{Mertens}, F. and {Lobanov}, A.~P. and {Walker}, R.~C. and {Hardee}, P.~E.},
        title = "{Kinematics of the jet in M 87 on scales of 100-1000 Schwarzschild radii}",
      journal = {\aap},
         year = 2016,
        month = oct,
       volume = {595},
          eid = {A54},
        pages = {A54},
          doi = {10.1051/0004-6361/201628829},
archivePrefix = {arXiv},
       eprint = {1608.05063},
 primaryClass = {astro-ph.HE},
       adsurl = {https://ui.adsabs.harvard.edu/abs/2016A&A...595A..54M}
}

@ARTICLE{Mertens2015,
       author = {{Mertens}, Florent and {Lobanov}, Andrei},
        title = "{Wavelet-based decomposition and analysis of structural patterns in astronomical images}",
      journal = {\aap},
         year = 2015,
        month = feb,
       volume = {574},
          eid = {A67},
        pages = {A67},
          doi = {10.1051/0004-6361/201424566},
archivePrefix = {arXiv},
       eprint = {1410.3732},
 primaryClass = {astro-ph.IM},
       adsurl = {https://ui.adsabs.harvard.edu/abs/2015A&A...574A..67M}
}

@ARTICLE{Tavecchio2014,
       author = {{Tavecchio}, F. and {Ghisellini}, G.},
        title = "{On the spine-layer scenario for the very high-energy emission of NGC 1275}",
      journal = {\mnras},
         year = 2014,
        month = sep,
       volume = {443},
       number = {2},
        pages = {1224-1230},
          doi = {10.1093/mnras/stu1196},
archivePrefix = {arXiv},
       eprint = {1404.6894},
 primaryClass = {astro-ph.HE},
       adsurl = {https://ui.adsabs.harvard.edu/abs/2014MNRAS.443.1224T}
}

@ARTICLE{Nalewajko2013,
       author = {{Nalewajko}, Krzysztof},
        title = "{The brightest gamma-ray flares of blazars}",
      journal = {\mnras},
         year = 2013,
        month = apr,
       volume = {430},
       number = {2},
        pages = {1324-1333},
          doi = {10.1093/mnras/sts711},
archivePrefix = {arXiv},
       eprint = {1211.0274},
 primaryClass = {astro-ph.HE},
       adsurl = {https://ui.adsabs.harvard.edu/abs/2013MNRAS.430.1324N}
}

@ARTICLE{Scargle2013,
       author = {{Scargle}, Jeffrey D. and {Norris}, Jay P. and {Jackson}, Brad and {Chiang}, James},
        title = "{Studies in Astronomical Time Series Analysis. VI. Bayesian Block Representations}",
      journal = {\apj},
         year = 2013,
        month = feb,
       volume = {764},
       number = {2},
          eid = {167},
        pages = {167},
          doi = {10.1088/0004-637X/764/2/167},
archivePrefix = {arXiv},
       eprint = {1207.5578},
 primaryClass = {astro-ph.IM},
       adsurl = {https://ui.adsabs.harvard.edu/abs/2013ApJ...764..167S}
}

@ARTICLE{Aleksic2012,
       author = {{Aleksi{\'c}}, J. and {Alvarez}, E.~A. and {Antonelli}, L.~A. and {Antoranz}, P. and {Asensio}, M. and {Backes}, M. and {Barres de Almeida}, U. and {Barrio}, J.~A. and {Bastieri}, D. and {Becerra Gonz{\'a}lez}, J. and {Bednarek}, W. and {Berger}, K. and {Bernardini}, E. and {Biland}, A. and {Blanch}, O. and {Bock}, R.~K. and {Boller}, A. and {Bonnoli}, G. and {Borla Tridon}, D. and {Bretz}, T. and {Ca{\~n}ellas}, A. and {Carmona}, E. and {Carosi}, A. and {Colin}, P. and {Colombo}, E. and {Contreras}, J.~L. and {Cortina}, J. and {Cossio}, L. and {Covino}, S. and {da Vela}, P. and {Dazzi}, F. and {de Angelis}, A. and {de Caneva}, G. and {de Cea Del Pozo}, E. and {de Lotto}, B. and {Delgado Mendez}, C. and {Diago Ortega}, A. and {Doert}, M. and {Dom{\'\i}nguez}, A. and {Dominis Prester}, D. and {Dorner}, D. and {Doro}, M. and {Eisenacher}, D. and {Elsaesser}, D. and {Ferenc}, D. and {Fonseca}, M.~V. and {Font}, L. and {Fruck}, C. and {Garc{\'\i}a L{\'o}pez}, R.~J. and {Garczarczyk}, M. and {Garrido}, D. and {Giavitto}, G. and {Godinovi{\'c}}, N. and {Gozzini}, S.~R. and {Hadasch}, D. and {H{\"a}fner}, D. and {Herrero}, A. and {Hildebrand}, D. and {H{\"o}hne-M{\"o}nch}, D. and {Hose}, J. and {Hrupec}, D. and {Huber}, B. and {Jogler}, T. and {Kadenius}, V. and {Kellermann}, H. and {Klepser}, S. and {Kr{\"a}henb{\"u}hl}, T. and {Krause}, J. and {La Barbera}, A. and {Lelas}, D. and {Leonardo}, E. and {Lewandowska}, N. and {Lindfors}, E. and {Lombardi}, S. and {L{\'o}pez}, M. and {L{\'o}pez-Coto}, R. and {L{\'o}pez-Oramas}, A. and {Lorenz}, E. and {Makariev}, M. and {Maneva}, G. and {Mankuzhiyil}, N. and {Mannheim}, K. and {Maraschi}, L. and {Mariotti}, M. and {Mart{\'\i}nez}, M. and {Mazin}, D. and {Meucci}, M. and {Miranda}, J.~M. and {Mirzoyan}, R. and {Mold{\'o}n}, J. and {Moralejo}, A. and {Munar-Adrover}, P. and {Niedzwiecki}, A. and {Nieto}, D. and {Nilsson}, K. and {Nowak}, N. and {Orito}, R. and {Paiano}, S. and {Paneque}, D. and {Paoletti}, R. and {Pardo}, S. and {Paredes}, J.~M. and {Partini}, S. and {Perez-Torres}, M.~A. and {Persic}, M. and {Peruzzo}, L. and {Pilia}, M. and {Pochon}, J. and {Prada}, F. and {Prada Moroni}, P.~G. and {Prandini}, E. and {Puerto Gimenez}, I. and {Puljak}, I. and {Reichardt}, I. and {Reinthal}, R. and {Rhode}, W. and {Rib{\'o}}, M. and {Rico}, J. and {R{\"u}gamer}, S. and {Saggion}, A. and {Saito}, K. and {Saito}, T.~Y. and {Salvati}, M. and {Satalecka}, K. and {Scalzotto}, V. and {Scapin}, V. and {Schultz}, C. and {Schweizer}, T. and {Shayduk}, M. and {Shore}, S.~N. and {Sillanp{\"a}{\"a}}, A. and {Sitarek}, J. and {Snidaric}, I. and {Sobczynska}, D. and {Spanier}, F. and {Spiro}, S. and {Stamatescu}, V. and {Stamerra}, A. and {Steinke}, B. and {Storz}, J. and {Strah}, N. and {Sun}, S. and {Suri{\'c}}, T. and {Takalo}, L. and {Takami}, H. and {Tavecchio}, F. and {Temnikov}, P. and {Terzi{\'c}}, T. and {Tescaro}, D. and {Teshima}, M. and {Tibolla}, O. and {Torres}, D.~F. and {Treves}, A. and {Uellenbeck}, M. and {Vogler}, P. and {Wagner}, R.~M. and {Weitzel}, Q. and {Zabalza}, V. and {Zandanel}, F. and {Zanin}, R. and {Pfrommer}, C. and {Pinzke}, A.},
        title = "{Detection of very-high energy {\ensuremath{\gamma}}-ray emission from <ASTROBJ>NGC 1275</ASTROBJ> by the MAGIC telescopes}",
      journal = {\aap},
         year = 2012,
        month = mar,
       volume = {539},
          eid = {L2},
        pages = {L2},
          doi = {10.1051/0004-6361/201118668},
archivePrefix = {arXiv},
       eprint = {1112.3917},
 primaryClass = {astro-ph.HE},
       adsurl = {https://ui.adsabs.harvard.edu/abs/2012A&A...539L...2A}
}

@ARTICLE{Nagai2010,
       author = {{Nagai}, Hiroshi and {Suzuki}, Kenta and {Asada}, Keiichi and {Kino}, Motoki and {Kameno}, Seiji and {Doi}, Akihiro and {Inoue}, Makoto and {Kataoka}, Jun and {Bach}, Uwe and {Hirota}, Tomoya and {Matsumoto}, Naoko and {Honma}, Mareki and {Kobayashi}, Hideyuki and {Fujisawa}, Kenta},
        title = "{VLBI Monitoring of 3C 84 (NGC 1275) in Early Phase of the 2005 Outburst}",
      journal = {\pasj},
         year = 2010,
        month = apr,
       volume = {62},
        pages = {L11},
          doi = {10.1093/pasj/62.2.L11},
archivePrefix = {arXiv},
       eprint = {1001.3852},
 primaryClass = {astro-ph.HE},
       adsurl = {https://ui.adsabs.harvard.edu/abs/2010PASJ...62L..11N}
}

@ARTICLE{Lister2009,
       author = {{Lister}, M.~L. and {Cohen}, M.~H. and {Homan}, D.~C. and {Kadler}, M. and {Kellermann}, K.~I. and {Kovalev}, Y.~Y. and {Ros}, E. and {Savolainen}, T. and {Zensus}, J.~A.},
        title = "{MOJAVE: Monitoring of Jets in Active Galactic Nuclei with VLBA Experiments. VI. Kinematics Analysis of a Complete Sample of Blazar Jets}",
      journal = {\aj},
         year = 2009,
        month = dec,
       volume = {138},
       number = {6},
        pages = {1874-1892},
          doi = {10.1088/0004-6256/138/6/1874},
archivePrefix = {arXiv},
       eprint = {0909.5100},
 primaryClass = {astro-ph.CO},
       adsurl = {https://ui.adsabs.harvard.edu/abs/2009AJ....138.1874L}
}

@ARTICLE{Abdo2009,
       author = {{Abdo}, A.~A. and {Ackermann}, M. and {Ajello}, M. and {Asano}, K. and {Baldini}, L. and {Ballet}, J. and {Barbiellini}, G. and {Bastieri}, D. and {Baughman}, B.~M. and {Bechtol}, K. and {Bellazzini}, R. and {Blandford}, R.~D. and {Bloom}, E.~D. and {Bonamente}, E. and {Borgland}, A.~W. and {Bregeon}, J. and {Brez}, A. and {Brigida}, M. and {Bruel}, P. and {Burnett}, T.~H. and {Caliandro}, G.~A. and {Cameron}, R.~A. and {Caraveo}, P.~A. and {Casandjian}, J.~M. and {Cavazzuti}, E. and {Cecchi}, C. and {Celotti}, A. and {Chekhtman}, A. and {Cheung}, C.~C. and {Chiang}, J. and {Ciprini}, S. and {Claus}, R. and {Cohen-Tanugi}, J. and {Colafrancesco}, S. and {Cominsky}, L.~R. and {Conrad}, J. and {Costamante}, L. and {Dermer}, C.~D. and {de Angelis}, A. and {de Palma}, F. and {Digel}, S.~W. and {Donato}, D. and {do Couto e Silva}, E. and {Drell}, P.~S. and {Dubois}, R. and {Dumora}, D. and {Farnier}, C. and {Favuzzi}, C. and {Finke}, J. and {Focke}, W.~B. and {Frailis}, M. and {Fukazawa}, Y. and {Funk}, S. and {Fusco}, P. and {Gargano}, F. and {Georganopoulos}, M. and {Germani}, S. and {Giebels}, B. and {Giglietto}, N. and {Giordano}, F. and {Glanzman}, T. and {Grenier}, I.~A. and {Grondin}, M.-H. and {Grove}, J.~E. and {Guillemot}, L. and {Guiriec}, S. and {Hanabata}, Y. and {Harding}, A.~K. and {Hartman}, R.~C. and {Hayashida}, M. and {Hays}, E. and {Hughes}, R.~E. and {J{\'o}hannesson}, G. and {Johnson}, A.~S. and {Johnson}, R.~P. and {Johnson}, W.~N. and {Kadler}, M. and {Kamae}, T. and {Kanai}, Y. and {Katagiri}, H. and {Kataoka}, J. and {Kawai}, N. and {Kerr}, M. and {Kn{\"o}dlseder}, J. and {Kuehn}, F. and {Kuss}, M. and {Latronico}, L. and {Lemoine-Goumard}, M. and {Longo}, F. and {Loparco}, F. and {Lott}, B. and {Lovellette}, M.~N. and {Lubrano}, P. and {Madejski}, G.~M. and {Makeev}, A. and {Mazziotta}, M.~N. and {McEnery}, J.~E. and {Meurer}, C. and {Michelson}, P.~F. and {Mitthumsiri}, W. and {Mizuno}, T. and {Moiseev}, A.~A. and {Monte}, C. and {Monzani}, M.~E. and {Morselli}, A. and {Moskalenko}, I.~V. and {Murgia}, S. and {Nakamori}, T. and {Nolan}, P.~L. and {Norris}, J.~P. and {Nuss}, E. and {Ohsugi}, T. and {Omodei}, N. and {Orlando}, E. and {Ormes}, J.~F. and {Paneque}, D. and {Panetta}, J.~H. and {Parent}, D. and {Pepe}, M. and {Pesce-Rollins}, M. and {Piron}, F. and {Porter}, T.~A. and {Rain{\`o}}, S. and {Razzano}, M. and {Reimer}, A. and {Reimer}, O. and {Reposeur}, T. and {Ritz}, S. and {Rodriguez}, A.~Y. and {Romani}, R.~W. and {Ryde}, F. and {Sadrozinski}, H.~F.-W. and {Sambruna}, R. and {Sanchez}, D. and {Sander}, A. and {Sato}, R. and {Parkinson}, P.~M. Saz and {Sgr{\`o}}, C. and {Smith}, D.~A. and {Smith}, P.~D. and {Spandre}, G. and {Spinelli}, P. and {Starck}, J.-L. and {Strickman}, M.~S. and {Strong}, A.~W. and {Suson}, D.~J. and {Tajima}, H. and {Takahashi}, H. and {Takahashi}, T. and {Tanaka}, T. and {Taylor}, G.~B. and {Thayer}, J.~G. and {Thompson}, D.~J. and {Torres}, D.~F. and {Tosti}, G. and {Uchiyama}, Y. and {Usher}, T.~L. and {Vilchez}, N. and {Vitale}, V. and {Waite}, A.~P. and {Wood}, K.~S. and {Ylinen}, T. and {Ziegler}, M. and {Aller}, H.~D. and {Aller}, M.~F. and {Kellermann}, K.~I. and {Kovalev}, Y.~Y. and {Kovalev}, Yu. A. and {Lister}, M.~L. and {Pushkarev}, A.~B.},
        title = "{Fermi Discovery of Gamma-ray Emission from NGC 1275}",
      journal = {\apj},
         year = 2009,
        month = jul,
       volume = {699},
       number = {1},
        pages = {31-39},
          doi = {10.1088/0004-637X/699/1/31},
archivePrefix = {arXiv},
       eprint = {0904.1904},
 primaryClass = {astro-ph.HE},
       adsurl = {https://ui.adsabs.harvard.edu/abs/2009ApJ...699...31A}
}

@ARTICLE{Savolainen2002,
       author = {{Savolainen}, T. and {Wiik}, K. and {Valtaoja}, E. and {Jorstad}, S.~G. and {Marscher}, A.~P.},
        title = "{Connections between millimetre continuum variations and VLBI structure in 27 AGN}",
      journal = {\aap},
         year = 2002,
        month = nov,
       volume = {394},
        pages = {851-861},
          doi = {10.1051/0004-6361:20021236},
       adsurl = {https://ui.adsabs.harvard.edu/abs/2002A&A...394..851S}
}

@ARTICLE{Jorstad2001,
       author = {{Jorstad}, Svetlana G. and {Marscher}, Alan P. and {Mattox}, John R. and {Aller}, Margo F. and {Aller}, Hugh D. and {Wehrle}, Ann E. and {Bloom}, Steven D.},
        title = "{Multiepoch Very Long Baseline Array Observations of EGRET-detected Quasars and BL Lacertae Objects: Connection between Superluminal Ejections and Gamma-Ray Flares in Blazars}",
      journal = {\apj},
         year = 2001,
        month = aug,
       volume = {556},
       number = {2},
        pages = {738-748},
          doi = {10.1086/321605},
archivePrefix = {arXiv},
       eprint = {astro-ph/0102012},
 primaryClass = {astro-ph},
       adsurl = {https://ui.adsabs.harvard.edu/abs/2001ApJ...556..738J}
}

@INPROCEEDINGS{Shepherd1997,
       author = {{Shepherd}, M.~C.},
        title = "{Difmap: an Interactive Program for Synthesis Imaging}",
    booktitle = {Astronomical Data Analysis Software and Systems VI},
         year = 1997,
       editor = {{Hunt}, Gareth and {Payne}, Harry},
       series = {Astronomical Society of the Pacific Conference Series},
       volume = {125},
        month = jan,
        pages = {77},
       adsurl = {https://ui.adsabs.harvard.edu/abs/1997ASPC..125...77S}
}

@ARTICLE{UrryPadovani1995,
       author = {{Urry}, C. Megan and {Padovani}, Paolo},
        title = "{Unified Schemes for Radio-Loud Active Galactic Nuclei}",
      journal = {\pasp},
         year = 1995,
        month = sep,
       volume = {107},
        pages = {803},
          doi = {10.1086/133630},
archivePrefix = {arXiv},
       eprint = {astro-ph/9506063},
 primaryClass = {astro-ph},
       adsurl = {https://ui.adsabs.harvard.edu/abs/1995PASP..107..803U}
}

@ARTICLE{Walker1994,
       author = {{Walker}, R.~C. and {Romney}, J.~D. and {Benson}, J.~M.},
        title = "{Detection of a VLBI Counterjet in NGC 1275: A Possible Probe of the Parsec-Scale Accretion Region}",
      journal = {\apjl},
         year = 1994,
        month = jul,
       volume = {430},
        pages = {L45},
          doi = {10.1086/187434},
       adsurl = {https://ui.adsabs.harvard.edu/abs/1994ApJ...430L..45W}
}

@ARTICLE{Strauss1992,
       author = {{Strauss}, Michael A. and {Huchra}, John P. and {Davis}, Marc and {Yahil}, Amos and {Fisher}, Karl B. and {Tonry}, John},
        title = "{A Redshift Survey of IRAS Galaxies. VII. The Infrared and Redshift Data for the 1.936 Jansky Sample}",
      journal = {\apjs},
         year = 1992,
        month = nov,
       volume = {83},
        pages = {29},
          doi = {10.1086/191730},
       adsurl = {https://ui.adsabs.harvard.edu/abs/1992ApJS...83...29S}
}

@ARTICLE{Hodgson2018,
       author = {{Hodgson}, Jeffrey A. and {Rani}, Bindu and {Lee}, Sang-Sung and {Algaba}, Juan Carlos and {Kino}, Motoki and {Trippe}, Sascha and {Park}, Jong-Ho and {Zhao}, Guang-Yao and {Byun}, Do-Young and {Kang}, Sincheol and {Kim}, Jae-Young and {Kim}, Jeong-Sook and {Kim}, Soon-Wook and {Miyazaki}, Atsushi and {Wajima}, Kiyoaki and {Oh}, Junghwan and {Kim}, Dae-won and {Gurwell}, Mark},
        title = "{KVN observations reveal multiple {\ensuremath{\gamma}}-ray emission regions in 3C 84?}",
      journal = {\mnras},
         year = 2018,
        month = mar,
       volume = {475},
       number = {1},
        pages = {368-378},
          doi = {10.1093/mnras/stx3041},
archivePrefix = {arXiv},
       eprint = {1802.02763},
 primaryClass = {astro-ph.HE},
       adsurl = {https://ui.adsabs.harvard.edu/abs/2018MNRAS.475..368H}
}

@ARTICLE{Giannios2009,
       author = {{Giannios}, Dimitrios and {Uzdensky}, Dmitri A. and {Begelman}, Mitchell C.},
        title = "{Fast TeV variability in blazars: jets in a jet}",
      journal = {\mnras},
         year = 2009,
        month = may,
       volume = {395},
       number = {1},
        pages = {L29-L33},
          doi = {10.1111/j.1745-3933.2009.00635.x},
archivePrefix = {arXiv},
       eprint = {0901.1877},
 primaryClass = {astro-ph.HE},
       adsurl = {https://ui.adsabs.harvard.edu/abs/2009MNRAS.395L..29G}
}

@ARTICLE{Cohen2007,
       author = {{Cohen}, M.~H. and {Lister}, M.~L. and {Homan}, D.~C. and {Kadler}, M. and {Kellermann}, K.~I. and {Kovalev}, Y.~Y. and {Vermeulen}, R.~C.},
        title = "{Relativistic Beaming and the Intrinsic Properties of Extragalactic Radio Jets}",
      journal = {\apj},
         year = 2007,
        month = mar,
       volume = {658},
        pages = {232},
          doi = {10.1086/511063},
       eprint = {astro-ph/0611642},
       adsurl = {https://ui.adsabs.harvard.edu/abs/2007ApJ...658..232C},
}

@ARTICLE{Hovatta2009,
       author = {{Hovatta}, T. and {Valtaoja}, E. and {Tornikoski}, M. and {L{\"a}hteenm{\"a}ki}, A.},
        title = "{Doppler factors, Lorentz factors and viewing angles for quasars, BL Lacertae objects and radio galaxies}",
      journal = {\aap},
         year = 2009,
        month = feb,
       volume = {494},
        pages = {527},
          doi = {10.1051/0004-6361:200811150},
       eprint = {0811.4278},
       adsurl = {https://ui.adsabs.harvard.edu/abs/2009A&A...494..527H},
}

@ARTICLE{VermeulenCohen1994,
       author = {{Vermeulen}, R.~C. and {Cohen}, M.~H.},
        title = "{Superluminal Motion Statistics and Cosmology}",
      journal = {\apj},
         year = 1994,
        month = aug,
       volume = {430},
        pages = {467},
          doi = {10.1086/174424},
       adsurl = {https://ui.adsabs.harvard.edu/abs/1994ApJ...430..467V},
}

@ARTICLE{Giovannini2018,
       author = {{Giovannini}, G. and {Savolainen}, T. and {Orienti}, M. and {Nakamura}, M. and {Nagai}, H. and {Kino}, M. and {Giroletti}, M. and {Hada}, K. and {Bruni}, G. and {Kovalev}, Y.~Y. and {Anderson}, J.~M. and {D'Ammando}, F. and {Hodgson}, J. and {Honma}, M. and {Krichbaum}, T.~P. and {Lee}, S.-S. and {Lico}, R. and {Lisakov}, M.~M. and {Lobanov}, A.~P. and {Petrov}, L. and {Sohn}, B.~W. and {Sokolovsky}, K.~V. and {Voitsik}, P.~A. and {Zensus}, J.~A. and {Tingay}, S.},
        title = "{A wide and collimated radio jet in 3C84 on the scale of a few hundred gravitational radii}",
      journal = {Nature Astronomy},
         year = 2018,
        month = apr,
       volume = {2},
        pages = {472-477},
          doi = {10.1038/s41550-018-0431-2},
archivePrefix = {arXiv},
       eprint = {1804.02198},
 primaryClass = {astro-ph.GA},
       adsurl = {https://scixplorer.org/abs/2018NatAs...2..472G}
}
\end{document}